\documentclass[12pt]{article}
\usepackage{fullpage}

\usepackage{float}
\usepackage{algorithm}
\usepackage{algorithmic}
\usepackage{multirow}
\usepackage{comment}
\usepackage{todonotes}
\usepackage[utf8]{inputenc} 
\usepackage{tikz}
\usepackage[T1]{fontenc}    
\usepackage{hyperref}       
\usepackage{url}            
\usepackage{booktabs}       
\usepackage{amsfonts}       
\usepackage{amsmath}
\usepackage{amsthm}
\usepackage{amssymb}
\usepackage{nicefrac}       
\usepackage{microtype}      
\usepackage{lipsum}		
\usepackage{graphicx}
\usepackage{subcaption}
\usepackage{natbib}
\usepackage{doi}
\usepackage{tikz}
\usepackage{pgfplots}
\usepackage[shortlabels]{enumitem}
\pgfplotsset{compat=1.18}
\newtheorem{theorem}{Theorem}
\newtheorem{lemma}[theorem]{Lemma}

\newtheorem{corollary}[theorem]{Corollary}

\newcommand{\opt}{\ensuremath{\mathsf{OPT}}}
\newcommand{\tsa}{\textsc{TSA}}
\newcommand{\tca}{\textsc{TCA}}
\newcommand{\dst}{\textsc{DST}}
\newcommand{\dsf}{\textsc{DSF}}
\newcommand{\gst}{\textsc{GST}}

\newcommand{\np}{\ensuremath{\mathsf{NP}}}
\newcommand{\p}{\ensuremath{\mathsf{P}}}
\newcommand{\fpt}{\ensuremath{\mathsf{FPT}}}
\newcommand{\xp}{\ensuremath{\mathsf{XP}}}

\newcommand{\zo}{\{0,1\}}

\newtheorem{definition}[theorem]{Definition}

\title{Approximation for Connectivity Augmentation Problems on Temporal Graphs}

\date{} 					

\author{
    \href{https://orcid.org/0009-0005-3588-1500}{\includegraphics[scale=0.06]{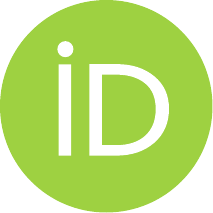}\hspace{1mm} Yantian Ding}
    \hspace{5mm}
    \href{https://orcid.org/0009-0001-8320-1291}{\includegraphics[scale=0.06]{orcid.pdf}\hspace{1mm} Kyryl Veremiov}
    \hspace{5mm}
    \href{https://orcid.org/0009-0008-9569-5146}{\includegraphics[scale=0.06]{orcid.pdf}\hspace{1mm} Iyad Wehbe} \\
    Gran Sasso Science Institute, Viale F. Crispi, 7 67100 L'Aquila, Italy\\
    \texttt{\{yantian.ding,kyryl.veremiov,iyad.wehbe\}@gssi.it} \\
}

\hypersetup{
pdftitle={Approximation for Connectivity Augmentation Problems on Temporal Graphs},
pdfsubject={cs.DM},
pdfauthor={Y.~Ding, K.~Veremiov, I.~Wehbe},
pdfkeywords={Temporal Connectivity Augmentation, Approximation Algorithms},
}

\begin{document}
\maketitle

\begin{abstract}
Journeys in temporal graphs use non-decreasing (non-strict) or strictly increasing (strict) time labels. Given a temporal graph, candidate temporal edges and a source $r$, Temporal Source Augmentation (TSA) asks for a minimum-size subset of candidates making every vertex reachable from $r$; Temporal Connectivity Augmentation (TCA) requires reachability between all ordered pairs. We establish cost-preserving equivalences with the $\{0,1\}$-weighted single-source and all-pairs Minimum Temporally Connected Subgraph problems, respectively, transferring known approximation and hardness results.

Let $n$ be the number of vertices, $T$ the maximum time label, and $\epsilon>0$ fixed. For strict journeys, we obtain a randomized $O(T\log n)$-approximation for \tsa{} in time $n^{O(T)}$, 
and $\Omega(\log n)$ poly-time inapproximability for every constant $T\geq2$, unless $\np\subseteq\mathsf{RP}$. For non-strict journeys at $T=2$, we establish an equivalence with binary-cost Group Steiner Tree, giving a randomized polynomial-time $O(\log^3 n)$-approximation and an $\Omega(\log^{2-\epsilon}n)$ lower bound unless $\np\subseteq\mathsf{BPTIME}(n^{\mathrm{polylog}\,n})$. For TCA, a direct reduction to Directed Steiner Forest yields a randomized $O((nT)^{2/3+\epsilon})$-approximation in expectation in both journey models. Under the same complexity assumption, TCA has subexponential inapproximability for non-strict $T\geq6$ and strict $T\geq24$. We also identify stronger inherited deterministic hardness for strict TCA via Minimum Aged Labeling.
\end{abstract}

\section{Introduction}
\label{sec:intro}
Temporal graphs model networks whose edges are available at discrete times; connectivity is defined by time-respecting paths (\emph{journeys}). Given a temporal graph $\mathcal G$, candidate temporal edges $F$ and source $r$, \emph{Temporal Source Augmentation} (TSA) minimizes $|F'|$ over $F'\subseteq F$ such that $r$ reaches every vertex in $\mathcal G\uparrow F'$ (the graph augmented by $F'$). \emph{Temporal Connectivity Augmentation} (TCA) requires reachability between all ordered pairs. Let $n$ be the vertex count, $M$ the total number of original and candidate temporal edges, $T$ the largest input time label, and $\epsilon>0$ an arbitrarily small fixed constant.

Bellitto et al.~\cite{bellitto2025temporal} proved that TSA and TCA are $\np$-complete at lifespan two in both journey models, even for simple input graphs or unrestricted candidates. Their Temporal Pairs Connectivity Augmentation (TPCA) is polynomial-time solvable for a constant number of demand pairs, but its edge-by-edge variant (one cost per static edge, regardless of labels) is $\np$-complete even for two pairs. Proposition~1 of~\cite{bellitto2025temporal} reduces temporal spanners to TCA using an empty initial graph and the spanner's edges as candidates; Section~\ref{sec:equivalence} extends this connection to weighted optimization.

\subsection{Related Work}
\label{sec:related}
\noindent\textbf{Temporal connectivity.}
Kempe, Kleinberg, and Kumar~\cite{kempe2000connectivity} provided foundational work on temporal networks and journeys. Generalizing connectivity is delicate, since reachability need not be symmetric or transitive.
Bhadra and Ferreira~\cite{bhadra2003complexity} extend connected components to evolving graphs, Jarry and Lotker~\cite{jarry2004connectivity} study connectivity under geometric assumptions on the underlying graph, and Casteigts, Corsini, and Sarkar~\cite{casteigts2024simple} propose a framework of temporal restrictions together with a hierarchy among them for reachability and complexity questions.
Stronger requirements are also studied: Kuhn, Lynch, and Oshman~\cite{kuhn2010distributed} require a connected spanning subgraph common to all snapshots in each window of bounded length, whereas we require temporal connectivity over the whole lifespan, and Michael et al.~\cite{michael2009maintaining} maintain connectivity of a robot swarm through distributed protocols, whereas we proceed by centralized augmentation.

\noindent\textbf{Spanners and temporally connected subgraphs.}
Kempe et al.~\cite{kempe2000connectivity} asked whether every temporally connected graph admits a sparse spanner.
Axiotis and Fotakis~\cite{axiotis2016size} answer negatively, exhibiting minimal temporally connected graphs with $\Theta(n^2)$ temporal edges, and also consider weaker connectivity requirements, which is the direction of our source and all-pairs formulations.
For temporal cliques, Akrida et al.~\cite{akrida2017complexity} study the complexity of optimal design without improving the asymptotic density, Casteigts, Peters, and Schoeters~\cite{casteigts2021temporal} show that $O(n\log n)$ edges suffice and give an algorithm, Casteigts et al.~\cite{casteigts2024sharp} establish sharp connectivity thresholds for random simple temporal graphs with consequences for sparse spanners, and Angrick et al.~\cite{angrick2024reduce} obtain linear spanners in several families of temporal cliques, leaving constrained cases open.
Refinements of the objective are also considered, namely robustness~\cite{bilo2022blackout} and inefficient networks~\cite{christiann2024inefficiently}.
Unlike temporal-spanner formulations, which preserve connectivity in a given temporal graph, augmentation distinguishes original temporal edges from purchasable candidates.

\noindent\textbf{Network design.}
The \emph{Minimum Temporally Connected Subgraph} (MTC) problem is the task of finding a minimum-weight spanning subgraph of a given temporally connected weighted temporal graph that preserves temporal connectivity among all vertex pairs. Its single-source variant, \(r\)-MTC, asks for a minimum-weight subgraph that preserves temporal connectivity from a designated source \(r\) to all other vertices. These problems were studied by Axiotis and Fotakis~\cite{axiotis2016size}. For \(r\)-MTC, they gave an \(O(n^{\epsilon})\)-approximation in polynomial time and an \(O(\log^3 n)\)-approximation in quasi-polynomial time, both obtained via an approximation-preserving reduction from \(r\)-MTC to \emph{Directed Steiner Tree} (DST); plugging into the same reduction the quasi-polynomial-time \(O(\log^2 k/\log\log k)\)-approximation algorithms for DST of Grandoni, Laekhanukit, and Li~\cite{grandoni2019} and, independently, of Ghuge and Nagarajan~\cite{ghuge2022} improves the quasi-polynomial bound for \(r\)-MTC to \(O(\log^2 n/\log\log n)\).
They also showed that \(r\)-MTC cannot be approximated within a factor \(O(\log^{2-\epsilon}n)\) unless \(\np\subseteq\mathsf{ZTIME}(n^{\mathrm{polylog}\,n})\).
For MTC, they provided a polynomial-time \(O(n^{1+\epsilon})\)-approximation by taking the union of single-source solutions, gave an alternative approximation via \emph{Directed Steiner Forest} (DSF), and proved a subexponential inapproximability bound \(\Omega(2^{\log^{1-\epsilon}n})\) unless \(\np\subseteq\mathsf{DTIME}(n^{\mathrm{polylog}\,n})\).
Both inapproximability bounds continue to hold when the temporal edge weights are restricted to $\{0,1\}$ (see Theorems~\ref{thm:tca_base_lower} and~\ref{thm:tsa_base}).
For $\ell$-layered DST with $k$ terminals, the path-tree construction of Friggstad et al.~\cite{friggstad2014}, combined with the height-dependent analysis of the Group Steiner Tree (GST) rounding of Garg, Konjevod, and Ravi~\cite{garg2000} observed by Friggstad et al., gives a randomized $O(\ell\log(2k))$-approximation in time $n^{O(\ell)}$ (see Theorem~\ref{thm:layered-dst}). For DSF, polynomial-time approximation guarantees include $O(n^{2/3+\epsilon})$ for general non-negative costs~\cite{berman2013approximation} and $O(n^{4/7+\epsilon})$ for uniform positive costs~\cite{abboud2024reachability}, improving the earlier $O(n^{3/5+\epsilon})$ bound~\cite{chlamtac2020approximating}.

\subsection{Our Contribution}
Our main contributions are the tight logarithmic randomized threshold for strict TSA at constant lifespan and the Group Steiner Tree (GST) characterization of non-strict lifespan-two TSA. Randomized guarantees have success probability at least $2/3$ unless stated in expectation.

\noindent\textbf{Equivalences.} TSA and TCA have cost-preserving equivalences with binary-weight $r$-MTC and MTC, respectively, in both journey models. Consequently, TSA admits a polynomial-time $O(n^\epsilon)$-approximation, and TCA a randomized polynomial-time approximation with expected ratio $O(\min\{n^{1+\epsilon},M^{2/3+\epsilon}\})$ (Theorem~\ref{thm:tca_base_upper}). Figure~\ref{fig:relations} summarizes the reductions.

\noindent\textbf{Parameterized upper bounds.} Write $T$-TSA and $T$-TCA for instances with labels at most $T$. For strict journeys, the time-expanded graph is a layered DAG. The path-tree reduction to GST (Theorem~\ref{thm:layered-dst}) yields a randomized $O(T\log n)$-approximation for strict $r$-MTC and TSA in time $n^{O(T)}$, hence a polynomial-time $O(\log n)$-approximation for constant $T$. Non-strict expansions need not be acyclic; for $T=2$, however, the equivalence with undirected binary-cost GST (Section~\ref{sec:gst}) gives a randomized $O(\log^3 n)$-approximation. For TCA, a direct reduction to DSF on the time-expanded graph and Berman et al.'s algorithm~\cite{berman2013approximation} yield a polynomial-time randomized $O(n^{2/3+\epsilon})$-approximation in expectation at constant lifespan in both models.

\noindent\textbf{Lower bounds.} Reductions from \textsc{Set Cover} and unit-cost GST give $\Omega(\log n)$ and $\Omega(\log^{2-\epsilon}n)$ hardness for strict and non-strict $2$-TSA, respectively. Thus strict TSA has a tight randomized $\Theta(\log n)$ threshold for constant $T\geq2$, unless $\np\subseteq\mathsf{RP}$. For non-strict TSA at $T\geq3$, the gap to the $O(n^\epsilon)$ upper bound remains open. The Symmetric Label Cover (SLC) reduction of Axiotis and Fotakis gives $\Omega(2^{\log^{1-\epsilon}n})$ hardness for non-strict TCA at $T\geq6$; label splitting extends it to strict TCA at $T\geq24$ (Theorem~\ref{thm:tca_base_lower}), separating strict TSA and TCA for fixed $T\geq24$ under the stated randomized hardness assumptions. Minimum Aged Labeling further gives deterministic strict TCA hardness at $T\geq3$ (Section~\ref{sec:mal-transfer}).

Table~\ref{tab:summary} summarizes the bounds.

\begin{table}[H]
\centering
\begin{tabular}{@{}lcccc@{}}
\toprule
Problem & Journey Type & Lifespan  & Upper Bound & Lower Bound \\
\midrule

\multirow{3}{*}{TSA}
& strict
& $2\leq T=O(1)$
& $O(\log n)$
& $\Omega(\log n)$ \\

& non-strict
& $2$
& $O(\log^3 n)$
& $\Omega(\log^{2-\epsilon}n)$ \\

& non-strict
& $3\leq T=O(1)$
& $O(n^{\epsilon})$
& $\Omega(\log^{2-\epsilon}n)$ \\

\midrule

\multirow{2}{*}{TCA}
& non-strict
& $2\leq T=O(1)$
& $O(n^{2/3+\epsilon})$
& \shortstack{$\Omega(2^{\log^{1-\epsilon}n})$\\
              {\footnotesize for $T\geq6$}} \\[2pt]

& strict
& $2\leq T=O(1)$
& $O(n^{2/3+\epsilon})$
& \shortstack{$\Omega(2^{\log^{1-\epsilon}n})$\\
              {\footnotesize for $T\geq24$}} \\

\midrule

TSA
& both
& unrestricted
& $O(n^{\epsilon})$
& $\Omega(\log^{2-\epsilon}n)$ \\

\midrule

TCA
& both
& unrestricted
& $O(\min\{n^{1+\epsilon},\,M^{2/3+\epsilon}\})$
& $\Omega(2^{\log^{1-\epsilon}n})$ \\

\bottomrule
\end{tabular}
\caption{Summary of polynomial-time approximation bounds (for each fixed $\epsilon>0$). Lower bounds exclude randomized algorithms under the respective assumptions in Theorems~\ref{thm:tca_base_lower}, \ref{thm:tsa_base}, \ref{thm:tight-strict} and Corollary~\ref{cor:gst-hard}. Section~\ref{sec:mal-transfer} gives additional deterministic strict TCA hardness at $T=2$ and fixed $T\geq3$.}
\label{tab:summary}
\end{table}

\section{Preliminaries}
\label{sec:prelim}

\subsection{Temporal Graphs and Journeys}

A \emph{temporal graph} \(\mathcal{G} = (V,E,\lambda)\) consists of a set \(V\) of vertices, a set \(E\subseteq \binom{V}{2}\) of undirected edges, and a labeling \(\lambda : E \to 2^{\mathbb{N}}\) that assigns to each edge a set of time steps when it is active. Here \(\mathbb N=\{1,2,\dots\}\).
A \emph{temporal edge} is a pair \((e,t)\) with \(e\in E\) and \(t\in \lambda(e)\). The \emph{lifespan} \(T = \max\{t \mid \exists e : t\in \lambda(e)\}\) is the largest time step. For each time step \(t\), the \emph{snapshot} \(\mathcal G_t = (V,E_t)\) has edges \(E_t = \{e \mid t\in \lambda(e)\}\). For an augmentation instance with temporal graph $\mathcal G$ and candidate temporal-edge set $F$, let $M=M_{\mathcal G}+M_F$ denote the total number of original and candidate temporal edges, where $M_{\mathcal G}=\sum_{e\in E}|\lambda(e)|$ and $M_F=|F|$. In an augmentation instance, the lifespan includes labels of both $\mathcal G$ and $F$.
For finite, explicitly listed temporal edges, replacing the distinct labels of the input by their increasing ranks preserves strict and non-strict journeys and all costs. The number of distinct labels $L$ is at most the number of temporal edges (at most $M$ for augmentation) and at most the original lifespan. We use this compression before any time expansion, mapping selected edges back to their original labels. Empty-label instances can be handled directly.

A \emph{journey} (or temporal path) from vertex \(u\) to vertex \(v\) is a sequence of temporal edges
\[
(\{u_0 = u, u_1\}, t_0), (\{u_1, u_2\}, t_1), \cdots, (\{u_{\ell-1}, u_{\ell} = v\}, t_{\ell-1})
\]
where $u_i\neq u_j$ for all $i,j\in\{0,1,\cdots,\ell\},i\neq j$, such that for each \(i\), \(\{u_{i-1}, u_i\} \in E_{t_{i-1}}\), and the time labels satisfy either \(t_0 \le t_1 \le \dots \le t_{\ell-1}\) (non-strict) or \(t_0 < t_1 < \dots < t_{\ell-1}\) (strict). 
A vertex \(v\) is \emph{reachable} from \(u\) if such a journey exists.  \(\mathcal{G}\) is \emph{temporally connected} if every ordered pair \((u,v)\) with \(u\neq v\) admits a journey from \(u\) to \(v\). Similarly, given a source vertex \(r\in V\), we say that \(\mathcal{G}\) is \emph{\(r\)-connected} (or \emph{temporally \(r\)-connected}) if for every \(v\in V\setminus\{r\}\), there exists a journey from \(r\) to \(v\).

\subsection{Problem Definitions}
\begin{definition}[TSA and TCA]\label{def:tca_tsa}
An instance of \tsa{} consists of a temporal graph \(\mathcal{G}=(V,E,\lambda)\), a set \(F\) of additional temporal edges, and a source vertex \(r\in V\). The goal is to find a minimum-size \(F'\subseteq F\) such that \(\mathcal{G}\uparrow F'\) (the temporal graph obtained by adding all edges of \(F'\)) is \(r\)-connected. In \tca{} the source is not given, and the goal is to make \(\mathcal{G}\uparrow F'\) temporally connected.
For an integer \(T\), we denote by \(T\)-TSA and \(T\)-TCA the restrictions in which all time steps occurring in \(\mathcal G\) and in \(F\) lie in \(\{1,\dots,T\}\), i.e.\ in which the lifespan is at most \(T\). Throughout, \(F\) contains no temporal edge of \(\mathcal G\), since such an edge can be removed from \(F\) without changing the optimum.
\end{definition}
\begin{definition}[MTC and $r$-MTC]\label{def:weighted-mtc}
An instance of weighted \emph{Minimum Temporally Connected} (weighted MTC) subgraph consists of a temporally connected temporal graph \(\mathcal{H}=(V,E,\lambda)\), where each temporal edge \((e,t)\) has a non-negative weight \(w(e,t)\in\mathbb{R}_{\ge 0}\).
The goal is to find a spanning subgraph of \(\mathcal{H}\) of minimum total weight that remains temporally connected.
The single-source variant, weighted \(r\)-MTC, assumes that the input is \(r\)-connected and requires the subgraph to remain \(r\)-connected for a given source vertex \(r\in V\).
\end{definition}
\begin{definition}[0-1 MTC and 0-1 $r$-MTC]\label{def:mtc}
The $0$-$1$ MTC problem (resp.\ $0$-$1$ $r$-MTC) is the special case of weighted MTC (resp.\ weighted \(r\)-MTC) where every temporal edge weight belongs to $\zo$.
The goal is to find a temporally connected spanning subgraph (resp.\ an $r$-connected subgraph) of minimum total weight.
\end{definition}

\begin{definition}[Directed Steiner Tree (DST)]\label{def:dst}
An instance of DST problem consists of a directed edge-weighted graph \(\hat{G}=(\hat{V},\hat{E})\) with edge costs \(c:\hat{E}\to\mathbb{R}_{\ge 0}\), a root vertex \(r\in\hat{V}\), and a set of terminals \(S\subseteq\hat{V}\).
The goal is to find a minimum-cost set of edges \(F\subseteq\hat{E}\) such that, in the subgraph \((\hat{V},F)\), the root \(r\) can reach every terminal in \(S\).
\end{definition}

We say that an instance of DST with root $r$ and terminal set $S$ is \emph{$\ell$-layered} if $\hat V$ can be partitioned into $V_0,V_1,\dots,V_\ell$ with $V_0=\{r\}$, $V_\ell=S$, and every edge $\{\hat u,\hat v\}\in\hat E$ satisfies $\hat u\in V_i$ and $\hat v\in V_{i+1}$ for some $0\le i<\ell$. 

\begin{definition}[Directed Steiner Forest (DSF)]\label{def:dsf}
An instance of DSF problem consists of a directed edge-weighted graph \(\hat{G}=(\hat{V},\hat{E})\) with edge costs \(c:\hat{E}\to\mathbb{R}_{\ge 0}\), and a collection of ordered terminal pairs \(D=\{(s_1,t_1),\dots,(s_k,t_k)\}\subseteq\hat{V}\times\hat{V}\).
The goal is to find a minimum-cost set of edges \(\hat F\subseteq\hat{E}\) such that, in the subgraph \((\hat{V},\hat F)\), for every pair \((s_i,t_i)\in D\), there is a directed path from \(s_i\) to \(t_i\).
\end{definition}

\begin{definition}[Group Steiner Tree (GST)]\label{def:gst}
An instance consists of an undirected multigraph $\Gamma=(W,A)$ with non-negative edge costs $c:A\to\mathbb R_{\geq 0}$, a root $\rho\in W$, and groups $g_1,\cdots,g_k\subseteq W$.
The goal is to find a minimum-cost edge set $X\subseteq A$ such that the vertex set of the connected component of $\rho$ in $(W,X)$ intersects every group. The cost is $c(X)=\sum_{a\in X}c(a)$.
\end{definition}
A feasible solution can be reduced to a tree without increasing its cost by retaining a spanning tree of the root's connected component.

\subsection{Time-Expanded Graphs and Normalization Lemma}
\label{sec:time-expanded}

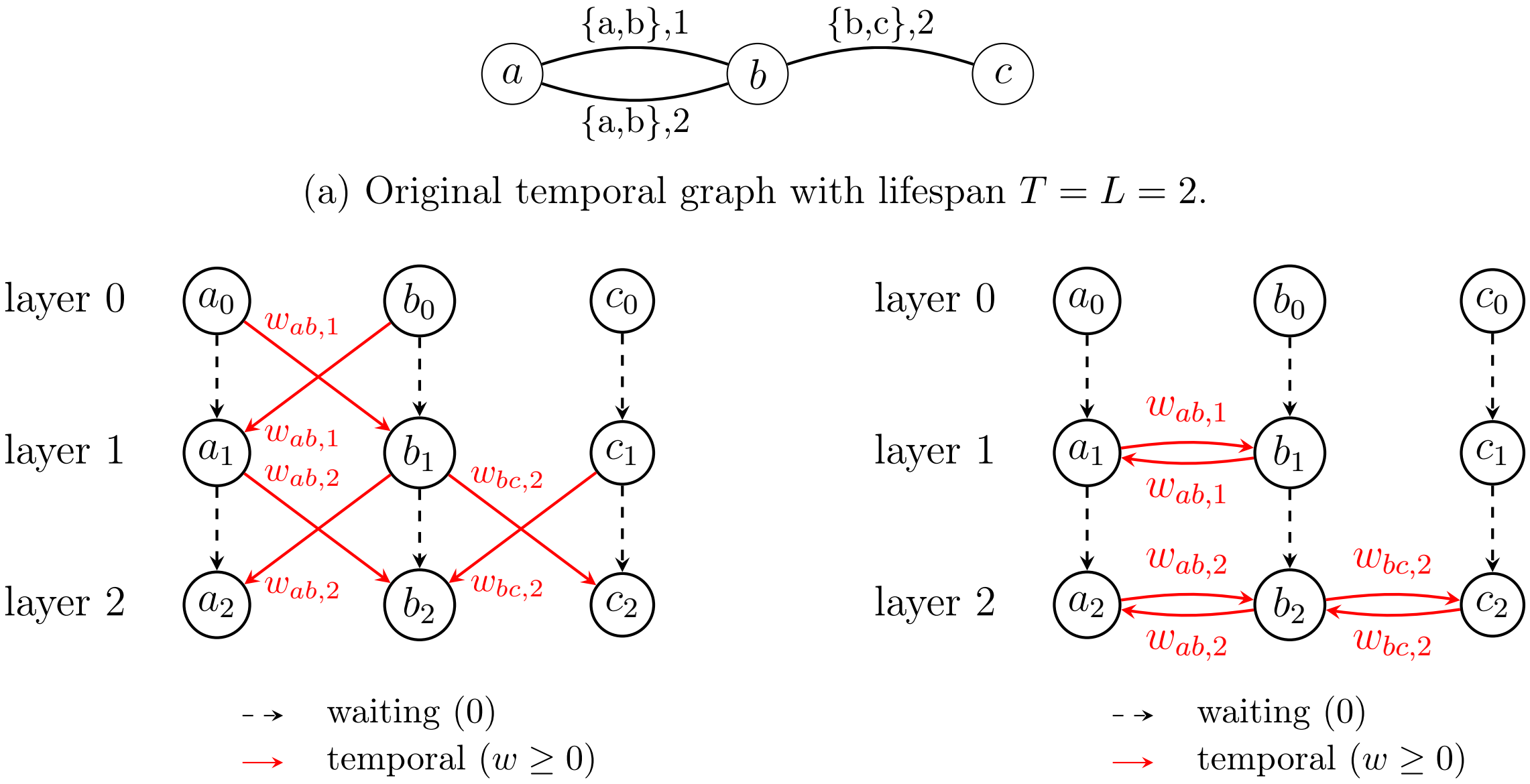
\begin{figure}[htbp]
\centering
\begin{subfigure}[b]{\textwidth}
\centering
\begin{tikzpicture}[
  scale=1.1,
  vrtx/.style={circle,draw,fill=white,inner sep=2pt,minimum size=0.6cm},
  every edge/.style={draw,thick},
  lbl/.style={font=\footnotesize,fill=white,inner sep=1pt}
]
  \node[vrtx] (a) at (0,0)   {\(a\)};
  \node[vrtx] (b) at (2.2,0) {\(b\)};
  \node[vrtx] (c) at (4.4,0) {\(c\)};

  \draw (a) edge[bend left=18] node[lbl,above] {\{a,b\},1} (b);
  \draw (a) edge[bend right=18] node[lbl,below] {\{a,b\},2} (b);
  \draw (b) edge[bend left=18] node[lbl,above] {\{b,c\},2}  (c);
\end{tikzpicture}
\caption{Original temporal graph with lifespan $T=L=2$.}
\label{fig:original-graph}
\end{subfigure}

\vspace{1em}
\begin{subfigure}[b]{0.48\textwidth}
\centering
\begin{tikzpicture}[
  >=stealth, thick, scale=1.0,
  vrtx/.style={circle,draw,fill=white,inner sep=2pt,minimum size=0.55cm},
  every edge/.style={draw,->},
  lbl/.style={font=\footnotesize,inner sep=2pt,fill=none}
]
  \node at (-0.5,2.5) {layer~0};
  \node at (-0.5,1.0) {layer~1};
  \node at (-0.5,-0.5){layer~2};

  \def\ax{1} \def\bx{3} \def\cx{5}

  \node[vrtx] (a0) at (\ax,2.5) {\(a_0\)};
  \node[vrtx] (b0) at (\bx,2.5) {\(b_0\)};
  \node[vrtx] (c0) at (\cx,2.5) {\(c_0\)};
  \node[vrtx] (a1) at (\ax,1.0) {\(a_1\)};
  \node[vrtx] (b1) at (\bx,1.0) {\(b_1\)};
  \node[vrtx] (c1) at (\cx,1.0) {\(c_1\)};
  \node[vrtx] (a2) at (\ax,-0.5) {\(a_2\)};
  \node[vrtx] (b2) at (\bx,-0.5) {\(b_2\)};
  \node[vrtx] (c2) at (\cx,-0.5) {\(c_2\)};

  \foreach \v in {a,b,c} {
    \draw[->,dashed] (\v0) -- (\v1);
    \draw[->,dashed] (\v1) -- (\v2);
  }

  \draw[->,red] (a0) -- (b1) node[lbl,pos=0.4,above=5pt] {\(w_{ab,1}\)};
  \draw[->,red] (b0) -- (a1) node[lbl,pos=0.6,below=8pt] {\(w_{ab,1}\)};

  \draw[->,red] (a1) -- (b2) node[lbl,pos=0.4,above=5pt] {\(w_{ab,2}\)};
  \draw[->,red] (b1) -- (a2) node[lbl,pos=0.6,below=8pt] {\(w_{ab,2}\)};

  \draw[->,red] (b1) -- (c2) node[lbl,pos=0.4,above=5pt] {\(w_{bc,2}\)};
  \draw[->,red] (c1) -- (b2) node[lbl,pos=0.6,below=8pt] {\(w_{bc,2}\)};

  \node at (\cx/2+0.5,-1.8) {\footnotesize
    \begin{tabular}{@{}ll@{}}
    \raisebox{0.4ex}{\tikz \draw[->,dashed] (0,0) -- (0.4,0);} & waiting (0) \\
    \raisebox{0.4ex}{\tikz \draw[->,red] (0,0) -- (0.4,0);} & temporal (\(w\ge0\)) \\
    \end{tabular}};
\end{tikzpicture}
\caption{Strict expansion.}
\label{fig:time-expansion-strict}
\end{subfigure}
\hfill
\begin{subfigure}[b]{0.48\textwidth}
\centering
\begin{tikzpicture}[
  >=stealth, thick, scale=1.0,
  vrtx/.style={circle,draw,fill=white,inner sep=2pt,minimum size=0.55cm},
  every edge/.style={draw,->},
  lbl/.style={font=\footnotesize,inner sep=1pt,fill=white}
]
  \node at (-0.5,2.5) {layer~0};
  \node at (-0.5,1.0) {layer~1};
  \node at (-0.5,-0.5){layer~2};

  \def\ax{1} \def\bx{3} \def\cx{5}

  \node[vrtx] (a0) at (\ax,2.5) {\(a_0\)};
  \node[vrtx] (b0) at (\bx,2.5) {\(b_0\)};
  \node[vrtx] (c0) at (\cx,2.5) {\(c_0\)};
  \node[vrtx] (a1) at (\ax,1.0) {\(a_1\)};
  \node[vrtx] (b1) at (\bx,1.0) {\(b_1\)};
  \node[vrtx] (c1) at (\cx,1.0) {\(c_1\)};
  \node[vrtx] (a2) at (\ax,-0.5) {\(a_2\)};
  \node[vrtx] (b2) at (\bx,-0.5) {\(b_2\)};
  \node[vrtx] (c2) at (\cx,-0.5) {\(c_2\)};

  \foreach \v in {a,b,c} {
    \draw[->,dashed] (\v0) -- (\v1);
    \draw[->,dashed] (\v1) -- (\v2);
  }

  \draw[->,red] (a1) edge[bend left=8] node[above] {\(w_{ab,1}\)} (b1);
  \draw[->,red] (b1) edge[bend left=8] node[below] {\(w_{ab,1}\)} (a1);

  \draw[->,red] (a2) edge[bend left=8] node[above] {\(w_{ab,2}\)} (b2);
  \draw[->,red] (b2) edge[bend left=8] node[below] {\(w_{ab,2}\)} (a2);

  \draw[->,red] (b2) edge[bend left=8] node[above] {\(w_{bc,2}\)} (c2);
  \draw[->,red] (c2) edge[bend left=8] node[below] {\(w_{bc,2}\)} (b2);

  \node at (\cx/2+0.5,-1.8) {\footnotesize
    \begin{tabular}{@{}ll@{}}
    \raisebox{0.4ex}{\tikz \draw[->,dashed] (0,0) -- (0.4,0);} & waiting (0) \\
    \raisebox{0.4ex}{\tikz \draw[->,red] (0,0) -- (0.4,0);} & temporal (\(w\ge0\)) \\
    \end{tabular}};
\end{tikzpicture}
\caption{Non‑strict expansion.}
\label{fig:time-expansion-nonstrict}
\end{subfigure}

\caption{Time‑expanded graphs for the example temporal graph.}
\label{fig:time-expansion}
\end{figure}

Given a weighted temporal graph \(\mathcal{H}\), after the label compression of Section~\ref{sec:prelim}, write $L$ for the number of distinct labels and hence its effective lifespan. We build a directed graph \(\hat G\) using the standard \emph{time-expanded graph} (or \emph{static expansion}) technique for temporal graphs~\cite{michail2016introduction}. The exact construction depends on whether journeys are strict or non-strict. Figure~\ref{fig:time-expansion} illustrates both constructions for a small temporal graph with lifespan \(L=2\), where dashed black arcs model waiting (weight \(0\)) and red arcs represent temporal arcs with their original weights.

\medskip
\noindent\textbf{Strict journeys.}
We create a \emph{strict time‑expanded graph} as follows:
\begin{itemize}
  \item For each vertex \(v\in V\) and each \(t=0,\dots,L\), create a copy \(v_t\) in layer \(t\).
  \item For each temporal edge \((\{u,v\},t)\) with weight \(w\), add the two directed arcs \(\{u_{t-1},v_t\}\) and \(\{v_{t-1},u_t\}\), both of weight \(w\).
  \item To allow waiting, for each vertex \(v\in V\) and \(t=0,\dots,L-1\) add a waiting arc \(\{v_t, v_{t+1}\}\) of weight \(0\).
\end{itemize}

All arcs go from a layer to the next. For the single-source problem with root $r$, we \emph{trim} the graph to match the layering convention of Definition~\ref{def:dst}: delete every layer-$0$ copy $v_0$ with $v\neq r$ (it is unreachable from $r_0$, since no arc enters layer $0$), and delete the layer-$L$ copy $r_L$ (it is not a terminal and has no outgoing arc). After trimming, the vertex set is partitioned into $V_0=\{r_0\},V_1,\dots,V_L=\{v_L : v\neq r\}$ with every arc joining $V_i$ to $V_{i+1}$; that is, the graph is \emph{$L$-layered} in the sense of Definition~\ref{def:dst}, with a singleton root layer and the terminal set as the last layer. Trimming removes no path from $r_0$ to any terminal $v_L$ with $v\neq r$, so it preserves the minimum cost of a directed Steiner tree connecting these terminals to $r_0$. For the all-pairs problem, we retain the untrimmed graph.

\medskip
\noindent\textbf{Non‑strict journeys.}
In the non‑strict model a journey may use several edges with the same time label. To capture this, we still create copies \(v_i\) for \(i=0,\dots,L\), but now the arcs representing a temporal edge \((\{u,v\},t)\) are the two \emph{intra-layer} arcs \(\{u_t,v_t\}\) and \(\{v_t,u_t\}\) of weight \(w\), in place of the arcs between consecutive layers of the strict expansion (see Figure~\ref{fig:time-expansion}(c)).
Waiting arcs \(\{v_i, v_{i+1}\}\) are also added as before.
The resulting graph is not a \emph{layered DAG} because of the intra-layer cycles: it is layered (the copies $v_t$ form layer $t$), but the intra-layer arcs create cycles.
Nevertheless, it correctly represents non‑strict journeys and can be used in our DSF reduction for TCA (Section~\ref{sec:tca_dsf}), which does not rely on layered structure.

\medskip
\noindent\textbf{Normalization.}
In both constructions every temporal edge is represented by at most two directed arcs (one per direction), and the cost of an arc equals the weight of the corresponding temporal edge.

The lemma below states that this translation preserves the optimal cost up to a small constant factor. We first fix some notation.

Throughout, $\opt_X$ denotes the optimal value of problem $X$ on the instance at hand, and $\opt_X(\cdot)$ denotes it when the instance is parameterized by the argument. For a temporal graph $\mathcal{H}$ and a temporal subgraph $S\subseteq\mathcal{H}$ we write $\mathrm{weight}(S)$ for the sum of the weights of the temporal edges of $S$; for the time-expanded graph $\hat G$ and a set $D$ of its arcs we write $\mathrm{cost}(D)$ for the sum of the arc weights (counting both arcs of a temporal edge separately). In particular:
\begin{itemize}
  \item $\opt_{r\text{-}\mathrm{MTC}}$ (resp.\ $\opt_{\mathrm{MTC}}$) is the minimum weight of a temporally
        $r$-connected (resp.\ temporally connected) spanning subgraph of $\mathcal{H}$;
  \item $\opt_{\mathrm{DST}}(\hat G)$ is the minimum total cost of a directed Steiner tree in $\hat G$ from $r_0$ to all terminals $v_L$ ($v\neq r$);
  \item $\opt_{\mathrm{DSF}}(\hat G)$ is the minimum total cost of a directed Steiner forest in $\hat G$ satisfying all demand pairs $(u_0,v_L)$ with $u\neq v$.
\end{itemize}

\medskip
\noindent\textbf{Tree structure of optimal $r$-connected subgraphs.}
We also record a structural fact used in the proof of Lemma~\ref{lem:normalize}(a): for an $r$-connected temporal graph $S$, there is a subset $S'\subseteq S$ of no larger weight whose underlying static graph is a tree rooted at $r$ and in which every temporal edge is used in a single direction. The argument covers both journey models.

Process the time steps $t=1,2,\dots,L$ in this order, maintaining a set $R\ni r$ of
\emph{attached} vertices, initially $R=\{r\}$.
\begin{itemize}
\item \emph{Strict model:} at step $t$, attach every vertex $v\notin R$ that is joined by an
      edge of $S$ with label $t$ to a vertex that belonged to $R$ at the beginning of step $t$.
\item \emph{Non-strict model:} at step $t$, repeatedly attach a vertex $v\notin R$ that is
      joined by an edge of $S$ with label $t$ to a vertex currently in $R$, until no such
      vertex exists.
\end{itemize}
When $v$ is attached through the temporal edge $(\{p(v),v\},t_v)\in S$, declare it the \emph{parent edge} of $v$. Parents are attached before their children, so the parent edges form a tree rooted at $r$, and along every parent chain the labels are non-decreasing (strictly increasing in the strict model); hence, the tree path from $r$ to each attached vertex is a journey.

Every vertex is attached: if $(r=u_0,\dots,u_k=v)$ is a journey in $S$ with labels $t_1\le\dots\le t_k$, then by induction $u_i$ belongs to $R$ after step $t_i$. Indeed, in the strict model $u_{i-1}$ already belongs to $R$ at the beginning of step $t_i$, since $t_{i-1}<t_i$, so the rule above attaches $u_i$; in the non-strict model $u_{i-1}$ belongs to $R$ at some moment of step $t_i$, and the repeated rule attaches $u_i$ in the same step.

The set $S'$ of parent edges is a subset of $S$, so $\mathrm{weight}(S')\le\mathrm{weight}(S)$ as weights are non-negative, and each of its edges is used in a single direction, from $p(v)$ to $v$.

\begin{lemma}[Normalization]\label{lem:normalize}
Let $\mathcal{H}$ be an $r$-MTC (resp.\ MTC) instance and let $\hat G$ be its time-expanded directed graph constructed as above (strict or non-strict, according to the journey model). Write $\mathrm{cost}(D)$ for the total arc weight of a set $D$ of arcs of $\hat G$ (counting both arcs of a temporal edge separately), and $\mathrm{weight}(S)$ for the total temporal-edge weight of a temporal subgraph $S$ of $\mathcal{H}$. Then:
\begin{enumerate}[(a)]
  \item For $r$-MTC, $\opt_{r\text{-}\mathrm{MTC}} = \opt_{\mathrm{DST}}(\hat G)$, and
        \emph{every} feasible DST solution $D$ of $\hat G$ yields a feasible $r$-connected
        temporal subgraph $S_D$ of $\mathcal{H}$ with
        $\mathrm{weight}(S_D) \le \mathrm{cost}(D)$.
  \item For MTC, $\opt_{\mathrm{MTC}} \le \opt_{\mathrm{DSF}}(\hat G) \le
        2 \cdot \opt_{\mathrm{MTC}}$, and \emph{every} feasible DSF solution $D$ of $\hat G$ yields a feasible temporally connected temporal subgraph $S_D$ of $\mathcal{H}$ with $\mathrm{weight}(S_D) \le \mathrm{cost}(D)$.
\end{enumerate}
All transformations run in polynomial time.
\end{lemma}

\begin{proof}
We use one arc-to-temporal construction throughout, and apply it to each problem.

\noindent\textbf{Construction.}
Given any set $D$ of arcs of $\hat G$, define the temporal subgraph $S_D \subseteq \mathcal{H}$ by including a temporal edge $e=(\{u,v\},t)$ of $\mathcal{H}$ \emph{exactly once} whenever at least one arc of $\hat G$ representing $e$, in one of its two directions, belongs to $D$. The representation of $e$ depends on the journey model, so we spell it out:
\begin{itemize}
  \item \emph{strict expansion:} include $e$ if $(u_{t-1},v_t)\in D$ or $(v_{t-1},u_t)\in D$;
  \item \emph{non-strict expansion:} include $e$ if $(u_{t},v_t)\in D$ or $(v_{t},u_t)\in D$.
\end{itemize}
In either expansion each temporal edge of $\mathcal{H}$ gives rise to at most two arcs of $\hat G$, one per direction, and each such arc carries the weight of $e$. Hence, every temporal edge is counted at most once in $\mathrm{weight}(S_D)$, while its two arcs may both be counted in
$\mathrm{cost}(D)$, so
\begin{equation}\label{eq:SD-ineq}
  \mathrm{weight}(S_D) \le \mathrm{cost}(D)
\end{equation}
for every $D$. 

\noindent\textbf{(a) $r$-MTC.}
\emph{Solution mapping.} Let $D$ be any feasible DST solution of $\hat G$, i.e.\ $r_0$ reaches every terminal $v_L$ ($v \neq r$) within $D$. For a terminal $v_L$, take a directed $r_0$--$v_L$ path in $D$, mapping its temporal arcs back to $\mathcal{H}$ through the correspondence above and deleting its waiting arcs yields a temporal walk from $r$ to $v$ inside $S_D$. In both expansions the layer index of a vertex is non-decreasing along any path of $\hat G$ (strictly increasing between consecutive temporal arcs in the strict expansion), so the resulting time labels are non-decreasing (resp.\ strictly increasing), and removing cycles yields a journey from $r$ to $v$ in $S_D$.
As this holds for every $v\neq r$, the subgraph $S_D$ is $r$-connected, and by \eqref{eq:SD-ineq} $\mathrm{weight}(S_D)\le\mathrm{cost}(D)$.

\emph{Optimal-value relation.} Let $S$ be an optimal $r$-connected temporal subgraph of
$\mathcal{H}$.
As shown by the tree-structure argument above, we may assume that $S$ consists of a tree rooted at $r$ with time-respecting root-to-vertex paths, so each tree edge needs only its outward direction. This argument covers both journey models and is consistent with the single-source reduction of~\cite[Theorem 3]{axiotis2016size}.

Let $D_S$ be the set of arcs of $\hat G$ corresponding to the directions actually used by the journeys of $S$, together with all waiting arcs, which have weight \(0\). Then $D_S$ is a feasible DST solution from $r_0$ to all terminals, and $\opt_{\mathrm{DST}}(\hat G) \le \mathrm{cost}(D_S) \le \mathrm{weight}(S) = \opt_{r\text{-}\mathrm{MTC}}$.

Combining the two: since $D$ above may be taken optimal, the solution mapping gives $\opt_{r\text{-}\mathrm{MTC}} \le \mathrm{weight}(S_D) \le \mathrm{cost}(D) = \opt_{\mathrm{DST}}(\hat G)$; with the previous inequality this yields $\opt_{r\text{-}\mathrm{MTC}} = \opt_{\mathrm{DST}}(\hat G)$. Consequently, an $\alpha$-approximate DST solution $D$ maps to an $r$-connected $S_D$ with $\mathrm{weight}(S_D) \le \alpha\cdot\opt_{\mathrm{DST}}(\hat G) = \alpha\cdot\opt_{r\text{-}\mathrm{MTC}}$.

\noindent\textbf{(b) MTC.}
\emph{Solution mapping.} Let $D$ be any feasible DSF solution of $\hat G$, i.e.\ $D$ contains a directed $u_0$--$v_L$ path for every ordered pair $(u,v)$, $u\neq v$. Fix such a pair and a path, mapping its temporal arcs back to $\mathcal{H}$ yields, for the same reason as in (a), a journey from $u$ to $v$ in $S_D$. Hence, $S_D$ is temporally connected and, by \eqref{eq:SD-ineq}, $\mathrm{weight}(S_D)\le\mathrm{cost}(D)$.

\emph{Optimal-value relation.} Let $S$ be an optimal temporally connected subgraph of $\mathcal{H}$. For each temporal edge of $S$, collect all directed arcs of $\hat G$ corresponding to the directions in which it is traversed by the journeys of $S$, and include all zero-cost waiting arcs. Let $D_S$ be the resulting set of arcs. Then $D_S$ satisfies all demand pairs $(u_0,v_L)$, and since each temporal edge contributes at most two arcs, $\mathrm{cost}(D_S) \le 2\,\mathrm{weight}(S) = 2\,\opt_{\mathrm{MTC}}$, so $\opt_{\mathrm{DSF}}(\hat G) \le \mathrm{cost}(D_S) \le 2\cdot\opt_{\mathrm{MTC}}$.

Combining: taking $D$ optimal in the solution mapping gives $\opt_{\mathrm{MTC}} \le \mathrm{weight}(S_D) \le \mathrm{cost}(D) = \opt_{\mathrm{DSF}}(\hat G)$, which together with the previous inequality yields $\opt_{\mathrm{MTC}} \le \opt_{\mathrm{DSF}}(\hat G) \le 2\cdot\opt_{\mathrm{MTC}}$.
Consequently, an $\alpha$-approximate DSF solution $D$ maps to a temporally connected $S_D$ with $\mathrm{weight}(S_D) \le \alpha\cdot\opt_{\mathrm{DSF}}(\hat G) \le 2\alpha\cdot\opt_{\mathrm{MTC}}$.

All constructions of $S_D$ from $D$ are polynomial-time. This completes the proof.
\end{proof}

\begin{theorem}[Approximation for layered DST]\label{thm:layered-dst}
Let $\hat G$ be a feasible $\ell$-layered DST instance with $N$ vertices and $k\geq 1$ terminals. There is a randomized $O(\ell\log(2k))$-approximation algorithm in time $N^{O(\ell)}$, up to polynomial factors in the input encoding length.
\end{theorem}
\begin{proof}
Following Friggstad et al.~\cite{friggstad2014}, unfold $\hat G$ into a tree whose nodes are directed paths starting at the root, including the trivial path. Join each nontrivial path to its maximal proper prefix, giving the tree edge the cost of the last arc of the path. For each terminal $t$, the paths ending at $t$ form a GST group.
An optimal DST solution can be chosen as an arborescence and lifts to a GST tree of the same cost. Conversely, projecting a feasible GST tree to the union of its corresponding arcs gives a feasible DST solution of no greater cost. Hence the optima are equal.
The tree has height at most $\ell$ and $N^{O(\ell)}$ nodes. Apply the randomized GST rounding of Garg, Konjevod, and Ravi~\cite{garg2000} without its height-reduction step. Its $O(\ell\log(2k))$ guarantee, observed by Friggstad et al.~\cite{friggstad2014}, is proved directly below, with success probability at least $2/3$. The procedure runs in time polynomial in the explicitly constructed tree. Projecting its output to DST proves the claim.
\end{proof}

\medskip
\noindent\textbf{Height-dependent rounding on trees.}
For completeness, we justify the height-dependent guarantee used in Theorem~\ref{thm:layered-dst}. Consider a rooted tree of height $h\geq1$ with $k\geq1$ nonempty groups of leaves. Solve the usual tree GST flow LP (edge capacities with a separate unit root-to-group flow for each group), minimizing capacity-weighted edge cost. An integral feasible tree induces feasible LP flows, so the LP optimum is at most the integral optimum.

For each group $g$, let $f_g(v)$ be its unit flow through vertex $v$. Decrease the capacity on the edge entering $v$ to $x_v=\max_g f_g(v)$, with $x_{\rho}=1$ for the root $\rho$. This does not increase cost and gives non-increasing capacities on every root path. In one GKR round, retain the root and, conditional on retaining a parent $u$, independently retain each child $v$ with probability $x_v/x_u$ (zero-capacity branches are omitted). Thus $\Pr[I_v=1]=x_v$, where $I_v$ indicates retention of $v$, and the expected cost of the rounded tree is at most the LP optimum.

For a fixed group $g$, set $Z=\sum_{v\in g:f_g(v)>0}f_g(v)I_v/x_v$. Then $\mathbb E[Z]=1$. For distinct leaves $u,v$ with lowest common ancestor $a$, the joint retention probability is $x_ux_v/x_a$. The diagonal terms of $\mathbb E[Z^2]$ sum to at most $1$, since $f_g(v)\leq x_v$. For each fixed $u$ and each proper ancestor $a$ of $u$, the sum of $f_g(v)$ over leaves $v$ with lowest common ancestor $a$ is at most $f_g(a)\leq x_a$. The corresponding ordered-pair contribution to the second moment is therefore at most $f_g(u)$ per ancestor. Summing over the at most $h$ ancestors and over $u$ gives $\mathbb E[Z^2]\leq h+1$. Cauchy--Schwarz yields $\Pr[Z>0]\geq1/(h+1)$.

Taking the union of $R=\lceil(h+1)\ln(6k)\rceil$ independent rounds misses some group with probability at most $1/6$ by the union bound. Its expected cost is at most $R$ times the LP optimum; by Markov's inequality its cost exceeds $6R$ times that optimum with probability at most $1/6$ (if the optimum is zero, the cost is zero almost surely). With probability at least $2/3$, the union is feasible and costs at most $O(h\log(2k))$ times the integral optimum. If the union is infeasible, return the whole tree as a feasible fallback. The LP, rounding and projection are polynomial in the explicit tree and input cost encoding. This proves the claimed bound for the path tree, where all groups consist of leaves and $h\leq\ell$.

\subsection{Directed Steiner Forest Approximation}
We also use the following approximation result for general DSF.

\begin{theorem}[DSF approximation~\cite{berman2013approximation}]
\label{thm:dsf}
There exists a polynomial-time randomized algorithm for Directed Steiner Forest with arbitrary edge costs whose \emph{expected} approximation ratio is \(O(n^{2/3+\epsilon})\) in an $n$-vertex graph.
\end{theorem}

\section{Equivalences and Inherited Bounds}
\label{sec:equivalence}

\subsection{Overview of Reductions}
\label{sec:relations}

\begin{figure}[H]
\centering
\resizebox{\linewidth}{!}{
\begin{tikzpicture}[
  every node/.style={align=center, font=\footnotesize},
  box/.style={draw, rounded corners, minimum width=2.2cm, minimum height=0.7cm, fill=#1!15},
  approxred/.style={->, >=stealth, thick, violet},
  special/.style={->, >=stealth, thick, dashed},
  alg/.style={->, >=stealth, thick, blue},
]

\node [box=violet] (dst) at (0,0) {DST\\(directed\\Steiner tree)};
\node [box=violet] (dsf) at (4,0) {DSF\\(directed\\Steiner forest)};

\node [box=red] (rmtc) at (0,-3) {(weighted)\\r-MTC};
\node [box=red] (mtc)  at (4,-3) {(weighted)\\MTC};

\node [box=green] (rmtc01) at (0,-5) {0-1 r-MTC};
\node [box=green] (mtc01)  at (4,-5) {0-1 MTC};

\node [box=blue] (slc) at (8.2,-5) {SLC\\(symmetric\\label cover)};
\draw [approxred] (slc.west) -- node[above] {\cite[Thm.~7]{axiotis2016size}}
      node[below] {$\Omega(2^{\log^{1-\epsilon}n})$} (mtc01.east);

\node [box=green] (tsa) at (0,-7) {TSA};
\node [box=green] (tca) at (4,-7) {TCA};

\draw [approxred] (dst.south) -- node[left] {\cite[Thms.~2--3]{axiotis2016size}}
      node[right] {$O(n^{\epsilon})$\\$\Omega(\log^{2-\epsilon}n)$} (rmtc.north);
\draw [approxred] (rmtc.north) -- (dst.south);

\draw [approxred] (mtc.north) -- node[left] {\cite[Thm.~6]{axiotis2016size}}
      node[right] {$O(M^{2/3+\epsilon})$} (dsf.south);

\draw [special] (rmtc) -- node[above] {union over\\all sources}
      node[below] {$O(n^{1+\epsilon})$} (mtc);

\draw [alg] (tsa)    -- node[left] {\textbf{Thm~\ref{thm:tsa_rmtc}}} (rmtc01);
\draw [alg] (rmtc01) -- (tsa);
\draw [alg] (tca)    -- node[left] {\textbf{Thm~\ref{thm:tca_mtc}}} (mtc01);
\draw [alg] (mtc01)  -- (tca);

\draw [special] (rmtc01) -- (rmtc);
\draw [special] (mtc01)  -- (mtc);

\node [box=blue, minimum width=2cm] (laydst) at (-5,-3) {Layered DST\\(via GST)};
\draw [alg] (rmtc.west) -- node[above] {time-expanded\\strict case only}
      node[below] {$O(\ell\log(2k))$-apx\\in $n^{O(\ell)}$ time} (laydst.east);
\draw [special] (laydst.north) -- (dst.west);

\node [box=blue, minimum width=2cm] (laydsf) at (9.5,-3) {DSF on the\\time-expanded\\graph};
\draw [alg] (mtc.east) -- node[above] {time-expanded}
      node[below] {$O((nT)^{2/3+\epsilon})$-apx} (laydsf.west);
\draw [special] (laydsf.north) -- (dsf.east);

\node [anchor=north west] at (-6.5,-8.2) {
  \begin{tabular}{@{}ll@{}}
  \raisebox{0.4ex}{\tikz \draw[approxred,thick] (0,0) -- (0.4,0);} & known reduction~\cite{axiotis2016size} \\
  \raisebox{0.4ex}{\tikz \draw[special,thick] (0,0) -- (0.4,0);} & special case \\
  \raisebox{0.4ex}{\tikz \draw[alg,thick] (0,0) -- (0.4,0);} & our reduction / algorithm \\
  \end{tabular}
};
\end{tikzpicture}
}
\caption{Relations among the problems. DST is known to be reducible to and from weighted $r$-MTC by approximation-preserving reductions, while the reduction from MTC to DSF is one-way. The $M$-dependent bound combines that reduction with the DSF approximation of~\cite{berman2013approximation}. We prove exact equivalences between the temporal connectivity augmentation problems and the $0$-$1$ ($r$-)MTC problems. For small lifespan, we exploit the layered structure for strict DST and the size of the time-expanded graph for DSF in both journey models.}
\label{fig:relations}
\end{figure}
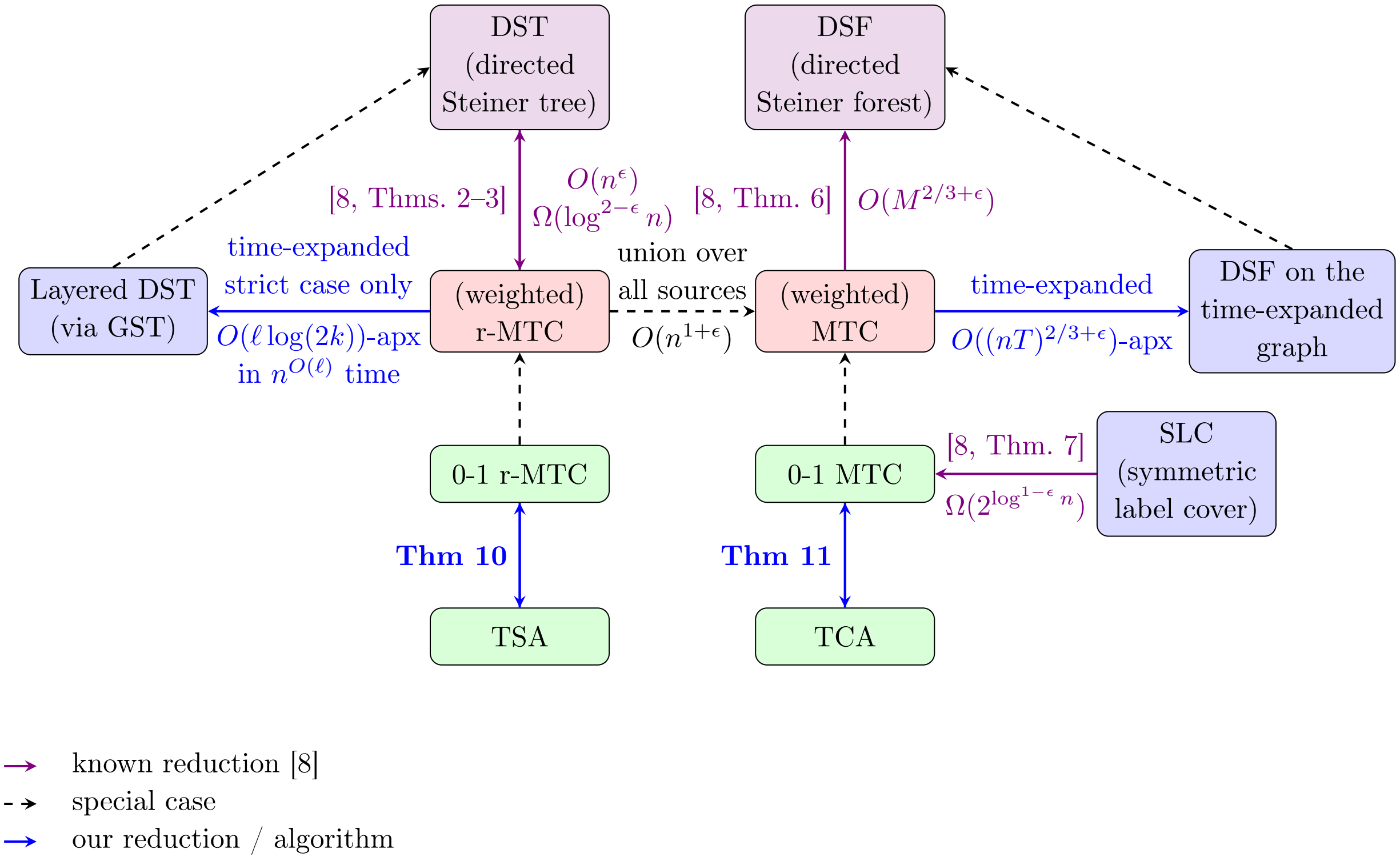

Figure~\ref{fig:relations} summarizes the reductions among the problems studied in this paper, including the known reductions we build on and the equivalences proved in this section.

\subsection{TSA and 0-1 \texorpdfstring{$r$}{r}-MTC}
\begin{theorem}\label{thm:tsa_rmtc}
TSA and $0$-$1$ $r$-MTC are polynomially equivalent under approximation-preserving reductions.
\end{theorem}

\begin{proof}

\emph{TSA $\to$ 0-1 r-MTC.}
Instance mapping: given a TSA instance $(\mathcal{G},F,r)$, build $\mathcal{H}$ on the same vertex set $V$, with every temporal edge of $\mathcal{G}$ of weight $0$ and every candidate edge of $F$ of weight $1$. If $\mathcal{H}$ is not $r$-connected, then $\mathcal{G}\uparrow F$ itself is not $r$-connected, so no feasible augmentation exists and the instance is trivial; assume otherwise.

Solution mapping: given any feasible solution $S$ of $\mathcal{H}$ (an $r$-connected spanning subgraph), let $F' = S \cap F$. Since $S \subseteq \mathcal{G} \uparrow F'$ and r-connectivity is monotone under adding temporal edges, $\mathcal{G}\uparrow F'$ is $r$-connected, so $F'$ is a feasible augmentation. Moreover, all edges of $\mathcal{G}$ have weight $0$ in $\mathcal{H}$, hence $weight(S) = |S \cap F| = |F'|$. The cost is preserved exactly.

\emph{0-1 r-MTC $\to$ TSA.}
Instance mapping: given a 0-1 r-MTC instance $\mathcal{H}$ ($r$-connected by definition), let $\mathcal{G}$ be the subgraph of its weight-$0$ edges and $F$ its weight-$1$ edges, together with the root $r$, this is a TSA instance.

Solution mapping: given any feasible augmentation $F'$ for $(\mathcal{G},F,r)$, let $S = \mathcal{G} \cup F'$. Then $\mathcal{G}\uparrow F' \subseteq S \subseteq \mathcal{H}$, so $S$ is an $r$-connected spanning subgraph of $\mathcal{H}$, and $weight(S) = |F'|$. Again, the cost is preserved exactly.

Both instance mappings are polynomial-time, and in each direction the cost of the produced solution equals the cost of the original one. Hence, an $\alpha$-approximation for either problem yields, via the solution mapping, an $\alpha$-approximation for the other.
\end{proof}

\subsection{TCA and 0-1 MTC}
\begin{theorem}\label{thm:tca_mtc}
TCA and $0$-$1$ MTC are polynomially equivalent under approximation-preserving reductions.
\end{theorem}

\begin{proof}
Identical to Theorem~\ref{thm:tsa_rmtc}, with ``\(r\)-connected'' replaced by ``temporally connected'' and ``\(r\)-connectivity is monotone'' by ``temporal connectivity is monotone''; the only difference is that the correspondence runs between augmentations and spanning subgraphs, and is again cost-preserving in both directions.
\end{proof}

\subsection{Bounds Inherited from MTC}
The equivalences transfer approximation algorithms and binary-weight hardness results for MTC and $r$-MTC. The upper-bound reductions of Axiotis and Fotakis~\cite[Theorems 3 and 6]{axiotis2016size} indicate how the reductions extend to strict journeys; below we justify the binary-weight lower bounds for both journey models.
\begin{theorem}[Upper bounds for TCA]\label{thm:tca_base_upper}
For any $\epsilon>0$, TCA admits a polynomial-time randomized approximation with expected ratio
\[
O\!\left(\min\{n^{1+\epsilon},\, M^{2/3+\epsilon}\}\right).
\]
The $O(n^{1+\epsilon})$ term is due to~\cite[Corollary 5]{axiotis2016size}: running an $O(n^{\epsilon})$-approximation for TSA from each of the $n$ sources and taking the union costs at most $n\cdot n^{\epsilon}=n^{1+\epsilon}$ times the optimum. The $M^{2/3+\epsilon}$ term follows by combining the reduction of~\cite[Theorem 6]{axiotis2016size} to a \dsf{} instance on $O(M)$ vertices (the strict variant uses $t_2>t_1$ rather than $t_2\geq t_1$, as specified in that proof) with the DSF algorithm of~\cite{berman2013approximation} (Theorem~\ref{thm:dsf}). This dominates the bound $O(M^\epsilon\min\{M^{4/5},(\Delta M)^{2/3}\})$ that~\cite[Theorem 6]{axiotis2016size} obtains for the same reduction, where $\Delta$ is the maximum degree of the underlying graph: indeed $\Delta\ge1$ gives $M^{2/3}\le\min\{M^{4/5},(\Delta M)^{2/3}\}$, and the improvement is
polynomial when $\Delta=M^{\Omega(1)}$.
\end{theorem}

\begin{theorem}[Lower bound for TCA]\label{thm:tca_base_lower}
For any fixed $\epsilon>0$, no randomized polynomial-time algorithm achieves an $O(2^{\log^{1-\epsilon}n})$-approximation (with success probability at least $2/3$) for non-strict $T$-TCA when $T\geq6$, or strict $T$-TCA when $T\geq24$, unless $\np\subseteq\mathsf{BPTIME}(n^{\mathrm{polylog}\,n})$. For deterministic algorithms the original assumption $\np\not\subseteq\mathsf{DTIME}(n^{\mathrm{polylog}\,n})$ suffices.
\end{theorem}
\begin{proof}
The Symmetric Label Cover (SLC) gap transfers via the binary-weight MTC reduction of~\cite[Theorem 7]{axiotis2016size}, which uses labels $0,1,\cdots,5$. Shifting these labels by one gives the non-strict bound by Theorem~\ref{thm:tca_mtc}.
For strict journeys, inspect the six snapshots of that reduction: labels $1,2,3,4$ form disjoint unions of stars, and all edges at labels $0$ and $5$ are incident to one of the two auxiliary hubs $p,q$. Hence a simple path in any snapshot has at most four edges. Replace every temporal edge of label $t$ by four copies of the same binary weight at labels $4t+1,\cdots,4t+4$. Every feasible non-strict subgraph lifts, by including all copies, to a strictly connected subgraph of at most four times the cost: assign successive edges of each same-label segment of a simple journey to successive labels in its block. In particular, lifting the full input gives a strictly temporally connected MTC instance. Conversely, projecting every selected copy to its original temporal edge and removing duplicates maps any strict solution to a non-strict one of no greater cost. No new vertices are introduced. Thus the SLC gap is preserved up to a constant factor, with lifespan at most $24$ and binary weights; apply Theorem~\ref{thm:tca_mtc} again.
The deterministic quasi-polynomial gap reduction from NP to SLC yields a bounded-error quasi-polynomial decision algorithm if a randomized polynomial-time approximation crosses the gap (constant factors are absorbed by choosing a smaller hardness exponent parameter). This gives the stated randomized assumption; the deterministic case follows in the same way.
\end{proof}

For the single-source version, DST hardness gives a polylogarithmic lower bound.

\begin{theorem}[Bounds for TSA]\label{thm:tsa_base}
For either journey model, TSA admits a polynomial-time $O(n^{\epsilon})$-approximation for any fixed $\epsilon>0$. No randomized polynomial-time algorithm achieves an $O(\log^{2-\epsilon}n)$-approximation with success probability at least $2/3$ unless $\np\subseteq\mathsf{BPTIME}(n^{\mathrm{polylog}\,n})$. For deterministic algorithms the assumption $\np\not\subseteq\mathsf{ZTIME}(n^{\mathrm{polylog}\,n})$ suffices.
\end{theorem}

The upper bound follows from~\cite[Theorem 3]{axiotis2016size}.

\begin{proof}
For the lower bound, use DST with binary costs (Lemma~\ref{lem:gst-unit}). We adapt the DST-to-$r$-MTC construction of~\cite[Theorem 2]{axiotis2016size} as follows, to make the simulation explicit for both journey models.
For a DST instance with $N$ original vertices, for each directed arc $a=(u,v)$ and each $i=1,\cdots,N-1$ introduce a distinct auxiliary vertex $z_{a,i}$, a zero-cost edge $\{u,z_{a,i}\}$ at time $2i-1$, and an edge $\{z_{a,i},v\}$ at time $2i$ of cost $c(a)$. Add zero-cost edges from $r$ to every auxiliary and nonterminal original vertex other than $r$ at time $2N+1$ (without adding edges to terminals). A DST arborescence lifts at equal cost by using the copy indexed by the depth of each arc's head. Its root-to-terminal paths are strict, and the final free edges reach all other vertices. Conversely, any simple journey from $r$ to a terminal cannot use a final free edge: it would have to end at a nonterminal or revisit $r$. Each two-edge traversal through an auxiliary vertex must go from $u$ to $v$, since the reverse traversal has decreasing labels and each auxiliary has only those two incident edges before the final time. Taking the union of the simulated directed arcs yields a feasible DST solution of no greater cost. The vertex count is polynomial in $N$, so the binary-weight hardness transfers to both journey models via Theorem~\ref{thm:tsa_rmtc}.
\end{proof}

\subsection{Connection with Minimum Aged Labeling}\label{sec:mal-transfer}
Minimum Aged Labeling (MAL), studied by Carnevale, D'Angelo and Olsen~\cite{carnevale2025label}, is a special case of strict TCA. For a static graph $(V,E)$ and maximum age $a$, start with the empty temporal graph on $V$ and offer $F=E\times\{1,\cdots,a\}$ as candidates. Label assignments and augmentations correspond at equal cost and preserve strict connectivity. For fixed $a$, the mapping is polynomial. Thus their deterministic hardness gives an $\Omega(\log n)$ lower bound for strict $2$-TCA unless $\p=\np$, and subexponential inapproximability for fixed $T\geq3$ unless $\np\subseteq\mathsf{DTIME}(2^{\mathrm{polylog}\,n})$. Theorem~\ref{thm:tca_base_lower} provides a separate randomized hardness transfer.

\section{Upper Bounds for Bounded Lifespan}
\label{sec:parameterized}

\subsection{Approximating \texorpdfstring{$r$}{r}-MTC and TSA (strict journeys)}
\label{sec:rmtc_tsa_strict}

We first give an approximation algorithm for weighted \(r\)-MTC on graphs with bounded lifespan, restricted to \emph{strict} journeys.
The algorithm relies on the layered structure of the strict time-expanded graph (Section~\ref{sec:time-expanded}) and the path-tree reduction for layered DST.

\begin{theorem}\label{thm:rmtc_strict}
For any \(r\)-MTC instance with strict journeys and lifespan \(T\), there exists a randomized algorithm that computes an \(O(T\log n)\)-approximate solution in time \(n^{O(T)}\), up to polynomial factors in the input encoding length.
\end{theorem}
\begin{proof}
Given a strict $r$-MTC instance $\mathcal H$, construct and trim its time-expanded graph $\hat G$ as in Section~\ref{sec:time-expanded}. Lemma~\ref{lem:normalize} gives $\opt_{r\text{-}\mathrm{MTC}}=\opt_{\mathrm{DST}}(\hat G)$. The graph has at most $T$ layers of arcs after compression, with $k\leq n$ terminals. Apply Theorem~\ref{thm:layered-dst} and map the returned DST solution to an $r$-connected temporal subgraph using Lemma~\ref{lem:normalize}, restoring original time labels. This yields a randomized $O(T\log n)$-approximation for $n\geq2$ (the one-vertex case is trivial).
Every vertex of the strict expansion has at most $n$ outgoing arcs, including its waiting arc. Thus its path tree has at most $1+n+\cdots+n^T=n^{O(T)}$ nodes. The construction and the GST algorithm take $n^{O(T)}$ time, up to polynomial factors in the input encoding length.
\end{proof}

\begin{corollary}\label{cor:tsa_strict}
For \emph{strict} TSA with lifespan \(T\), there exists a randomized \(O(T\log n)\)-approximation running in time \(n^{O(T)}\), up to polynomial factors in the input encoding length.
In particular, for constant \(T\) we have a polynomial-time \(O(\log n)\)-approximation.
\end{corollary}
\begin{proof}
By the equivalence of Theorem~\ref{thm:tsa_rmtc}, strict TSA is exactly \(0\)-\(1\) \(r\)-MTC under strict journeys.
Since \(0\)-\(1\) \(r\)-MTC is a special case of weighted \(r\)-MTC, the algorithm of Theorem~\ref{thm:rmtc_strict} applies directly.
\end{proof}

For non-strict TSA the time-expanded graph is not a layered DAG (Section~\ref{sec:time-expanded}), so the bounded-height path-tree approach does not apply directly. The best known polynomial-time upper bound for non-strict TSA is the
\(O(n^{\epsilon})\)-approximation inherited from $r$-MTC (Theorem~\ref{thm:tsa_base}); for lifespan two, Section~\ref{sec:gst} improves this to \(O(\log^3 n)\). In quasi-polynomial time, the ratio \(O(\log^2 n/\log\log n)\) is known for every lifespan and both journey models. It follows from the reduction of \cite[Theorem 3]{axiotis2016size} from \(r\)-MTC to DST, which maps \(\rho(k)\)-approximations for DST (with \(k\) terminals) to \(\rho(n)\)-approximations for \(r\)-MTC, and from the quasi-polynomial-time \(O(\log^2k/\log\log k)\)-approximation algorithms for DST of~\cite{grandoni2019,ghuge2022}.

\subsection{Non-strict $2$-TSA and Group Steiner Tree}
\label{sec:gst}

Throughout this subsection journeys are \emph{non-strict}.
In non-strict $2$-TSA, a vertex is reachable from the source if its connected component in the augmented second snapshot intersects the set of vertices reachable in the augmented first snapshot (Lemma~\ref{lem:reach2}). Thus, selecting candidate edges in the first snapshot determines which components still require connections in the second snapshot. We capture these requirements using groups in an undirected GST instance (Definition~\ref{def:gst}), and prove approximation-preserving reductions in both directions in Theorem~\ref{thm:gst-equiv}. This yields a polylogarithmic approximation for non-strict $2$-TSA and, by Corollary~\ref{cor:gst-hard}, a stronger inapproximability bound than for strict $2$-TSA.

\medskip\noindent\textbf{Notation.}
Let \((\mathcal G,F,r)\) be an instance of non-strict \(2\)-TSA with snapshot edge sets \(E_1,E_2\); recall that we may assume that \(F\) contains no temporal edge of \(\mathcal G\).
For \(F'\subseteq F\) and \(t\in\{1,2\}\) let \(F'_t=\{e:(e,t)\in F'\}\); in particular \(F_t\) is the set of candidate edges with label \(t\) and \(E_t\cap F_t=\emptyset\).
For a set \(A\) of static edges on \(V\), let \(\mathcal C(A)\) be the set of (vertex sets of) connected components of \((V,A)\).
Put
\[
\mathcal C_2:=\mathcal C(E_2),\qquad \mathcal K_2:=\mathcal C(E_2\cup F_2),
\]
so every member of \(\mathcal K_2\) is a union of members of \(\mathcal C_2\).
For \(R\subseteq V\) let \(U(R):=\{C\in\mathcal C_2 : C\cap R=\emptyset\}\), and call \(R\) \emph{admissible} if it intersects every \(K\in\mathcal K_2\).

\begin{definition}[\gst{} with $0$-$1$ costs]\label{def:gst01}
This is the restriction of Definition~\ref{def:gst} in which $c:A\to\{0,1\}$.
\end{definition}

\begin{lemma}[Reachability at lifespan two]\label{lem:reach2}
For $F'_1\subseteq F_1$, let $R_1(F'_1)$ be the vertex set of the connected component of $r$ in $(V,E_1\cup F'_1)$.
For any $F'\subseteq F$ and any $v\in V\setminus\{r\}$, the vertex $v$ is reachable from $r$ in $\mathcal G\uparrow F'$ if and only if the vertex set of the connected component of $v$ in $(V,E_2\cup F'_2)$ intersects $R_1(F'_1)$.
In particular, this includes vertices reached using only time-$1$ edges, since $v\in R_1(F'_1)$ already guarantees a non-empty intersection.
\end{lemma}

\begin{proof}
(\(\Rightarrow\)) Take a journey from \(r\) to \(v\).
Its labels are non-decreasing and lie in $\{1,2\}$. Split the journey at the vertex $u$ reached after its last time-$1$ edge, taking $u=r$ if there is no such edge. The time-$1$ prefix is a path from $r$ to $u$ in $(V,E_1\cup F'_1)$, so $u\in R_1(F'_1)$. The time-$2$ suffix is a path from $u$ to $v$ in $(V,E_2\cup F'_2)$. Either path may have length zero: in particular, if the journey uses only time-$1$ edges, then $u=v$.
Hence, \(v\) lies in the snapshot-\(2\) component of \(u\in R_1(F'_1)\).

(\(\Leftarrow\)) Let \(u\in R_1(F'_1)\) lie in the component of \(v\) in \((V,E_2\cup F'_2)\).
Concatenating a time-$1$ path from $r$ to $u$ with a time-$2$ path from $u$ to $v$ gives a walk with non-decreasing labels. Again, either path may have length zero.
If a vertex repeats, delete the closed subwalk between its two occurrences; the remaining labels are still non-decreasing.
Repeating this yields a journey from \(r\) to \(v\).
\end{proof}

\begin{lemma}[Connecting all snapshot-\(2\) components to a fixed set]\label{lem:second-layer}
Let \(R\subseteq V\) be non-empty.
\begin{enumerate}[(i)]
\item If \(R\) is not admissible, no \(F'_2\subseteq F_2\) makes every component of \((V,E_2\cup F'_2)\) intersect \(R\).
\item If \(R\) is admissible, there is a set \(F'_2\subseteq F_2\) of size exactly \(|U(R)|\), computable in polynomial time, such that every component of \((V,E_2\cup F'_2)\) intersects \(R\), and every such set has size at least \(|U(R)|\).
\end{enumerate}
\end{lemma}

\begin{proof}
(i) Every component of \((V,E_2\cup F'_2)\) is contained in a component of \((V,E_2\cup F_2)\).
If some \(K\in\mathcal K_2\) does not intersect \(R\), then no vertex of \(K\) lies in a component intersecting \(R\).

(ii) Let \(Q\) be the multigraph with node set \(U(R)\cup\{\rho_R\}\) obtained from the graph on \(\mathcal C_2\) whose edges are the edges of \(F'_2\) (each joining the \(E_2\)-components of its endpoints) by merging all components that intersect \(R\) into the single node \(\rho_R\) and deleting loops.
We claim:
\begin{equation}\label{eq:Qconn}
\text{every component of }(V,E_2\cup F'_2)\text{ intersects }R
\iff Q\text{ is connected.}
\end{equation}
Components of \((V,E_2\cup F'_2)\) correspond to components of the graph on \(\mathcal C_2\) with edges \(F'_2\).
If each of these contains a node intersecting \(R\), every node of \(Q\) is joined to \(\rho_R\) by the image of a path.
Conversely, if \(Q\) is connected, take a node \(C\) and a path in \(Q\) from \(C\) to \(\rho_R\); its prefix up to the first visit of \(\rho_R\) lifts to a path in the graph on \(\mathcal C_2\) ending at a component that intersects \(R\).

\emph{Lower bound.} \(Q\) has \(|U(R)|+1\) nodes, so by~\eqref{eq:Qconn} any valid \(F'_2\) has at least \(|U(R)|\) edges.
\emph{Upper bound.} Let \(Q^{\mathrm{full}}\) be \(Q\) built from all of \(F_2\).
Every \(K\in\mathcal K_2\) intersects \(R\) (admissibility), i.e.\ every component of the graph on \(\mathcal C_2\) with edge set \(F_2\) contains a node intersecting \(R\); by~\eqref{eq:Qconn} (with \(F_2\) in place of \(F'_2\)) \(Q^{\mathrm{full}}\) is connected.
A spanning tree of \(Q^{\mathrm{full}}\) has \(|U(R)|\) edges; take the corresponding edges of \(F_2\).
\end{proof}

\begin{lemma}[Cost formula]\label{lem:cost-formula}
For \(F'_1\subseteq F_1\) let \(R=R_1(F'_1)\) and define \(c^\ast(F'_1)=|F'_1|+|U(R)|\) if \(R\) is admissible and \(c^\ast(F'_1)=\infty\) otherwise.
Then
\[
\opt_{2\text{-}\tsa}(\mathcal G,F,r)=\min_{F'_1\subseteq F_1}c^\ast(F'_1).
\]
Moreover, for every \(F'_1\) with \(c^\ast(F'_1)<\infty\) a feasible \(F'\subseteq F\) with \(|F'|=c^\ast(F'_1)\) can be computed in polynomial time.
\end{lemma}

\begin{proof}
By Lemma~\ref{lem:reach2}, \(F'=F'_1\cup F'_2\) is feasible if and only if every component of \((V,E_2\cup F'_2)\) intersects \(R=R_1(F'_1)\).
Apply Lemma~\ref{lem:second-layer}.
\end{proof}

\begin{theorem}[Non-strict \(2\)-TSA is equivalent to \(0\)-\(1\) \gst{}]\label{thm:gst-equiv}
\begin{enumerate}[(a)]
\item From an instance of non-strict \(2\)-TSA with \(n\) vertices one can construct in polynomial time an instance of \gst{} with \(0\)-\(1\) costs, at most \(2n\) vertices and at most \(2n\) groups, with the same optimum, such that \emph{both} directions are realised by cost-nonincreasing maps: every solution of \gst{} becomes a solution of $2$-TSA of no larger cost, and conversely.
\item From an instance of \gst{} with \(0\)-\(1\) costs one can construct in polynomial time an instance of non-strict \(2\)-TSA with the same optimum, such that every solution of the latter yields a solution of the former of the same cost.
\end{enumerate}
In particular, approximation ratios transfer in both directions without loss.
\end{theorem}
\begin{proof}
\emph{(a)} Let \(\Gamma=(W,A)\) with \(W=V\cup\{z_C : C\in\mathcal C_2\}\) and the following arcs: every \(e\in E_1\) with cost \(0\); every \(e\in F_1\) with cost \(1\); and for every \(C\in\mathcal C_2\) an arc \(d_C=\{r,z_C\}\) with cost \(1\).
The root is \(r\).
The groups are \(K\) for every \(K\in\mathcal K_2\) (``hard'' groups) and \(C\cup\{z_C\}\) for every \(C\in\mathcal C_2\) (``soft'' groups).
Then \(|W|\le 2n\) and there are at most \(2n\) groups.

\smallskip\noindent\emph{From \(2\)-TSA to \gst{}.}
Let \(F'\) be feasible and \(R=R_1(F'_1)\).
By Lemma~\ref{lem:reach2} every component of \((V,E_2\cup F'_2)\) intersects \(R\); since members of \(\mathcal K_2\) are unions of such components, \(R\) is admissible.
Put \(X=E_1\cup F'_1\cup\{d_C : C\in U(R)\}\).
The component of \(r\) in \((W,X)\) is \(R\cup\{z_C : C\in U(R)\}\), so the root component intersects every hard group (each is contained in \(V\) and \(R\) is admissible), it intersects every soft group \(C\cup\{z_C\}\) (either \(C\) intersects \(R\) or \(C\in U(R)\)), and by Lemma~\ref{lem:second-layer}(ii)
\(c(X)=|F'_1|+|U(R)|\le|F'_1|+|F'_2|=|F'|\).

\smallskip\noindent\emph{From \gst{} to \(2\)-TSA.}
Let \(X\) be a solution; adding the cost-\(0\) arcs \(E_1\) keeps it feasible, so assume \(E_1\subseteq X\).
Put \(X_1=X\cap F_1\) and \(D=\{C : d_C\in X\}\), and let \(R=R_1(X_1)\).
The vertices \(z_C\) are pendant at \(r\), so the component of \(r\) in \((W,X)\) is \(R\cup\{z_C : C\in D\}\).
Hence, \(R\) intersects every hard group, i.e.\ it is admissible, and the root component intersects every soft group, which means \(U(R)\subseteq D\).
By Lemma~\ref{lem:cost-formula} we obtain in polynomial time a feasible \(F'\) with \(|F'|=|X_1|+|U(R)|\le|X_1|+|D|=c(X)\).
Together with the previous paragraph, the optima coincide.

\medskip\noindent\emph{(b)} Let \((\Gamma=(W,A),c,\rho,g_1,\dots,g_k)\) be given, with groups non-empty, and let \(A_0,A_1\) be the arcs of cost \(0\) and \(1\).
Without loss of generality \(\Gamma\) is simple (drop dominated parallel arcs).
Construct the vertex set
\[
V=W\ \cup\ \{w^j : j\in[k],\,w\in g_j\}\ \cup\ \{b_1,\dots,b_k\},\qquad r=\rho,
\]
the temporal graph with snapshot edges
\[
E_1=A_0\cup\{\{w,w^j\}: w\in g_j\},\qquad
E_2=\{\{w^j,b_j\}: w\in g_j\}\cup\{\{w,\rho\}: w\in W\setminus\{\rho\}\},
\]
and candidates \(F=\{(a,1): a\in A_1\}\) (so \(F_2=\emptyset\)).
The copies \(w^j\) keep the groups pairwise disjoint; without them, overlapping groups would merge into a single snapshot-\(2\) component.

Then \(\mathcal K_2=\mathcal C_2=\{W\}\cup\{S_j : j\in[k]\}\) with \(S_j=\{b_j\}\cup\{w^j : w\in g_j\}\).
Any \(R\ni\rho\) intersects \(W\), and for admissible \(R\) we have \(U(R)=\emptyset\); so \(c^\ast(F'_1)=|F'_1|\) if \(R_1(F'_1)\) intersects every \(S_j\) and \(\infty\) otherwise (Lemma~\ref{lem:cost-formula}).
In snapshot \(1\) the copy \(w^j\) is pendant at \(w\) and \(b_j\) is isolated, so \(R_1(F'_1)\) intersects \(S_j\) iff the component of \(\rho\) in \((W,A_0\cup F'_1)\) intersects \(g_j\).
Adding all zero-cost edges to a feasible GST solution preserves feasibility and cost. Thus, after this normalization, the mapping $F'_1\mapsto X=A_0\cup F'_1$ preserves feasibility and cost in both directions, proving equality of the optima.
\end{proof}

\begin{corollary}\label{cor:gst-apx}
For non-strict $2$-TSA, there is a randomized polynomial-time approximation with expected ratio $O(\log^3 n)$. By Markov's inequality and repetition with verified solution costs, a constant-probability guarantee can also be obtained.
Any further progress on \gst{} with \(0\)-\(1\) costs transfers to non-strict \(2\)-TSA.
\end{corollary}
\begin{proof}
Apply Theorem~\ref{thm:gst-equiv}(a). Adding all zero-cost edges to a feasible GST solution does not increase its cost, so contracting their connected components preserves the optimum. In the contracted graph, retain the connected component containing the root and restrict groups to it (an empty group signals infeasibility).
Let $N$ be the resulting number of vertices and $k$ the number of groups, with $N,k\leq 2n$. If $N=1$ the contracted instance is trivial. Combine the tree rounding of Garg, Konjevod, and Ravi~\cite{garg2000} with a dominating tree-metric embedding of expected distortion $O(\log(2N))$~\cite{fakcharoenphol2004}. On each sampled tree $\tau$, take the union of $O(\log(2N)\log(2k))$ independent GKR rounding rounds, choosing the constant so that the probability of missing any group is at most $1/k$. By the analysis in~\cite{garg2000}, the expected cost of this union is at most $\beta\opt_{\mathrm{GST}}(\tau)$, where $\beta=O(\log(2N)\log(2k))$. If the union is infeasible, return the union of a cheapest root-to-group path for each group, of cost at most $k\opt_{\mathrm{GST}}(\tau)$. The expected fallback contribution is at most $\opt_{\mathrm{GST}}(\tau)$, so the conditional expected output cost is at most $(\beta+1)\opt_{\mathrm{GST}}(\tau)$. Averaging over the embedding and mapping back by shortest paths and zero-cost edges gives expected ratio $O(\log^2(2N)\log(2k))=O(\log^3 n)$ for $n\geq2$. The GST-to-TSA mapping completes the proof; the one-vertex case is trivial.
\end{proof}

\subsection{TCA via a Direct Reduction to Directed Steiner Forest}
\label{sec:tca_dsf}

Running the TSA algorithm of Corollary~\ref{cor:tsa_strict} from every source would multiply the ratio by a factor $n$. Formulating TCA directly as a Directed Steiner Forest problem on the time-expanded graph avoids this. The reduction works for both strict and non-strict journeys, since the \dsf{} algorithm needs neither a layered DAG nor an acyclic graph.

\begin{theorem}\label{thm:tca_dsf}
For any TCA instance (strict or non-strict) with lifespan \(T\), there is a randomized algorithm whose expected approximation ratio is
\[
O\bigl((nT)^{2/3+\epsilon}\bigr),
\]
running in time polynomial in input size.
\end{theorem}
\begin{proof}
Given a TCA instance \((\mathcal{G},F)\) with lifespan \(T\), compress the labels of both $\mathcal G$ and $F$ to $1,\cdots,L$, where $L\leq\min\{T,M\}$. Build the untrimmed time-expanded graph \(\hat G\) (strict or non-strict) as in Section~\ref{sec:time-expanded}, using cost \(0\) for original edges and \(1\) for candidate edges.
Add one demand pair \((u_0, v_L)\) for each ordered pair of distinct vertices \(u,v\).
There are $n(n-1)$ demand pairs. The graph has $N=n(L+1)$ vertices and $nL+2M$ arcs, polynomial in the explicit input size.
We run the \(O(N^{2/3+\epsilon})\)-approximation algorithm for DSF (Theorem~\ref{thm:dsf}) on
\(\hat G\). The returned solution has expected cost at most
\(O\big(N^{2/3+\epsilon}\big)\cdot\opt_{\mathrm{DSF}}(\hat G)
\le O\big((nT)^{2/3+\epsilon}\big)\cdot(2\cdot\opt_{\mathrm{TCA}})\), by Lemma~\ref{lem:normalize} and $L\leq T$. The mapping of Lemma~\ref{lem:normalize}, followed by retaining the selected candidate edges and restoring their original labels, gives a feasible TCA solution of no greater cost.
\end{proof}

\begin{corollary}\label{cor:tca_const}
For constant lifespan \(T=O(1)\) the time-expanded graph has \(N=n(L+1)=O(n)\) vertices, so the algorithm of Theorem~\ref{thm:tca_dsf} runs in polynomial time and yields a randomized \(O(n^{2/3+\epsilon})\)-approximation in expectation, for both strict and non-strict journeys.
\end{corollary}

Selecting the cheapest feasible output of this algorithm and the algorithms of Theorem~\ref{thm:tca_base_upper} gives expected ratio $O(\min\{n^{1+\epsilon},M^{2/3+\epsilon},(nL)^{2/3+\epsilon}\})$. At constant lifespan this improves on the $n^{1+\epsilon}$ term and, for sufficiently dense instances, on the $M^{2/3+\epsilon}$ term; the latter coincides with the expansion bound when $M=\Theta(nL)$.

The DSF instance has costs in $\{0,1\}$. The $O(n^{4/7+\epsilon})$ approximation of Abboud and Bodwin~\cite{abboud2024reachability} applies to \emph{uniform positive} edge costs and thus does not apply directly. Contracting strongly connected components of the $0$-cost arcs can still leave $0$-cost arcs between distinct components, such as waiting arcs. In the strict expansion, which is acyclic, no distinct vertices are merged by this contraction. Whether the binary-cost structure permits an improved approximation ratio is left open.

\section{Lower Bounds for Constant Lifespan}
\label{sec:tightlb}
We next establish lower bounds for the approximation ratios of Section~\ref{sec:parameterized}. For strict journeys a reduction from \textsc{Set Cover} yields \(\Omega(\log n)\) inapproximability already at lifespan \(T=2\), matching Corollary~\ref{cor:tsa_strict} (Section~\ref{sec:sc-strict}). For non-strict journeys the bound we obtain is stronger, \(\Omega(\log^{2-\epsilon}n)\), and comes from the hardness of unit-cost \gst{} through the correspondence of Section~\ref{sec:gst}.

\subsection{Strict Journeys: Reduction from \textsc{Set Cover} to $2$-TSA}
\label{sec:sc-strict}
\begin{lemma}\label{lem:sc-strict-approx}
There is a polynomial-time approximation-preserving reduction from \textsc{Set Cover} to strict $2$-TSA that preserves the optimal value exactly.
Hence, any $\alpha$-approximation for strict $2$-TSA implies an $\alpha$-approximation for \textsc{Set Cover}.
\end{lemma}

\begin{proof}
Let $(U,\mathcal{S})$ be a \textsc{Set Cover} instance with universe
$U=\{e_1,e_2,\dots,e_p\}$, $p=|U|$, and family $\mathcal{S}=\{S_1,S_2,\dots,S_q\}$, $q=|\mathcal{S}|$.
Construct a strict $2$-TSA instance $(\mathcal{G},F,r)$ as follows:
\begin{itemize}
  \item Vertices: $r$, a vertex $u_i$ for each $S_i\in\mathcal{S}$, and a vertex $v_j$
        for each $e_j\in U$. (Hence, the produced instance has $p+q+1$ vertices.)
  \item Original temporal graph $\mathcal{G}$ (edges of cost $0$):
  \begin{itemize}
    \item For every $i,j$ with $e_j\in S_i$, add the edge $(\{u_i,v_j\},2)$.
    \item For every $i$, add the edge $(\{r,u_i\},2)$.
  \end{itemize}
  \item Candidate set $F$: for every $i$, the edge $(\{r,u_i\},1)$ with cost $1$.
\end{itemize}
All time labels belong to $\{1,2\}$.

\noindent
\emph{Set cover $\Rightarrow$ augmentation.}
Let $\mathcal{C}\subseteq\mathcal{S}$ be a set cover of size $k$. Take $F' = \{(\{r,u_i\},1) \mid S_i\in\mathcal{C}\}$.
Consider any vertex:
\begin{itemize}
  \item For an element vertex $v_j$, choose $S_i\in\mathcal{C}$ containing $e_j$. The edges $\{r,u_i\}$ at time one and $\{u_i,v_j\}$ at time two form a strict journey.
  \item For a set vertex $u_i$, if $S_i\in\mathcal{C}$ it is reached at time $1$. Otherwise, it is reached via the free edge $(\{r,u_i\},2)$.
\end{itemize}
Thus, all vertices are reached and $|F'| = k$.

\noindent
\emph{Augmentation $\Rightarrow$ set cover.}
Let $F'$ be a feasible augmentation of size $k$.
Define $\mathcal{C} = \{S_i \mid (\{r,u_i\},1)\in F'\}$.
Consider any element vertex $v_j$.
The only original edges incident to $v_j$ are at time $2$, connecting it to some $u_i$.
A strict journey from $r$ to $v_j$ must therefore use a time-$1$ edge to some $u_{i_0}$ and then, at the strictly later time $2$, the edge $(\{u_{i_0},v_j\},2)$.
Hence, there exists $(\{r,u_{i_0}\},1)\in F'$ with $e_j\in S_{i_0}$, so $\mathcal{C}$ covers $e_j$.
Thus, $\mathcal{C}$ is a set cover with $|\mathcal{C}|\le k$.

The reduction is polynomial-time, and the cost of the augmentation equals the size of the set cover.
Therefore, any $\alpha$-approximation for strict $2$-TSA yields an $\alpha$-approximation for \textsc{Set Cover}.
\end{proof}

\subsection{Inapproximability Consequences}\label{sec:para-cor}
\textsc{Set Cover} is NP-hard to approximate within $(1-\epsilon)\ln s$ for every fixed $\epsilon\in(0,1)$, where $s$ is the explicit instance size~\cite{dinur2014analytical}. With $p$ elements and $q$ sets, Lemma~\ref{lem:sc-strict-approx} produces $n=p+q+1$ vertices. Using the usual explicit representation with indexed elements and sets, $s$ is polynomially related to $p+q$ (relabel if necessary), so $\log s=\Theta(\log n)$. The logarithmic hardness therefore transfers to strict $2$-TSA.

The Set Cover gap reduction is deterministic, and a feasible cover and its cost can be checked in polynomial time. Thus a randomized approximation crossing the gap yields an RP algorithm for NP (accept only if a verified low-cost solution is found). This also applies after the cost-preserving TSA reduction.

\begin{corollary}\label{cor:lb-const}
Strict $2$-TSA has no randomized polynomial-time $o(\log n)$-approximation with success probability at least $2/3$, unless $\np\subseteq\mathsf{RP}$; the deterministic lower bound holds unless $\p=\np$.
\end{corollary}

The hardness of Corollary~\ref{cor:lb-const} already holds at lifespan $T=2$. Since any $f(T)\cdot n^{O(1)}$-time (\fpt~in $T$) algorithm restricted to $T=2$ runs in polynomial time, the $\Omega(\log n)$ lower bound applies to \fpt~algorithms as well: \emph{no randomized \fpt-in-$T$ algorithm can approximate \emph{strict} TSA within $o(\log n)$ with success probability at least $2/3$ unless $\np\subseteq\mathsf{RP}$}. In particular, parameterizing by $T$
cannot yield a constant-factor approximation in \fpt~time. On the positive side, the matching $O(\log n)$ approximation for strict TSA is achieved in time $n^{O(T)}$, which is \xp~in $T$. Whether it can be improved to genuine \fpt~time $f(T)\cdot n^{O(1)}$ (for the same or a slightly worse ratio) remains open.

\subsection{Tightness for Strict TSA, and the Non‑strict Gap}
\label{sec:tightness-strict}

Corollary~\ref{cor:lb-const} and the polynomial-time \(O(\log n)\)-approximation for \emph{strict} TSA (Corollary~\ref{cor:tsa_strict}) give matching bounds for every constant lifespan bound $T\geq2$. At $T=1$, strict TSA and TCA are exactly solvable by adding the missing required direct edges incident to the source or between all pairs, respectively, if available.

\begin{theorem}[Tight bound for strict TSA]\label{thm:tight-strict}
For any constant $T\geq2$, strict $T$-TSA admits a randomized polynomial-time $O(\log n)$-approximation. Unless $\np\subseteq\mathsf{RP}$, no randomized polynomial-time $o(\log n)$-approximation with success probability at least $2/3$ exists. Thus its randomized approximation threshold is $\Theta(\log n)$ under this assumption.
\end{theorem}

\begin{proof}
\emph{Upper bound.} For constant $T$, Corollary~\ref{cor:tsa_strict} gives an $O(\log n)$-approximation for strict $T$-TSA.
\emph{Lower bound.} Every $2$-TSA instance is also a $T$-TSA instance, because its time labels are taken from $\{1,2\}\subseteq\{1,\dots,T\}$ (the same underlying temporal graph, just viewed as a $T$-lifespan instance). Hence, a randomized polynomial-time $\alpha$-approximation for $T$-TSA would also $\alpha$-approximate every $2$-TSA instance, and in particular the hard instances produced by Lemma~\ref{lem:sc-strict-approx}. Since viewing a $2$-TSA instance as a $T$-TSA instance keeps the number of vertices $n$ unchanged and $2$-TSA is $\Omega(\log n)$-hard by Corollary~\ref{cor:lb-const}, the same bound holds for strict $T$-TSA.
\end{proof}

For non-strict journeys the best \emph{polynomial-time} upper bound for lifespan \(T\ge3\) is still the \(O(n^{\epsilon})\) bound inherited from $r$-MTC (Theorem~\ref{thm:tsa_base}), because the layered-DST technique does not extend to non-strict graphs.
For \(T=2\), Section~\ref{sec:gst} gives an \(O(\log^3 n)\)-approximation. The lower bounds are uniform: by Corollary~\ref{cor:gst-hard} and the containment \(2\)-TSA $\subseteq$ \(T\)-TSA (the argument of Theorem~\ref{thm:tight-strict}), non-strict \(T\)-TSA is \(\Omega(\log^{2-\epsilon}n)\)-hard for every constant \(T\ge2\). For \(T\ge3\), a gap remains between the polylogarithmic lower bound and the $O(n^\epsilon)$ upper bound.

Under the bounded-error quasi-polynomial-time hardness assumption, strict TSA has a polylogarithmic lower bound for unrestricted lifespan (Theorem~\ref{thm:tsa_base}), whereas its randomized approximation threshold is $\Theta(\log n)$ for constant $T\geq2$ (Theorem~\ref{thm:tight-strict}).

\begin{lemma}[\gst{} and \dst{} with unit costs]\label{lem:gst-unit}
Assume $\np\not\subseteq\mathsf{BPTIME}(n^{\mathrm{polylog}\,n})$ for randomized algorithms, or $\np\not\subseteq\mathsf{ZTIME}(n^{\mathrm{polylog}\,n})$ for deterministic algorithms.
Then for every \(\epsilon>0\) no polynomial-time algorithm (with success probability at least $2/3$ in the randomized case) approximates \gst{} within \(\log^{2-\epsilon}k\), even on trees with unit edge costs whose groups consist of leaves, where \(k\) is the number of groups.
The same holds for DST with costs in \(\{0,1\}\), within a factor \(\Omega(\log^{2-\epsilon}n')\), where \(n'\) is the number of vertices.
\end{lemma}
\begin{proof}
We use the hard instances of Halperin and Krauthgamer~\cite[Theorem 1.1]{halperin2003polylogarithmic}, whose parameters are given in Sections 3.3 and 4.3 of that paper: a complete rooted tree of arity \(2m^{\ell}a^{\ell}\) and height \(H\), where \(a\) is a constant, an edge at level \(h\) has weight \((2m^{\ell})^{-h}\), the groups consist of leaves, \(\ell=\log m\), \(H=(\log m)^{\alpha}\) for a constant \(\alpha\), and the number \(k\) of groups satisfies \(\log k=\Theta(\ell H\log m)\).
Hence, the tree has at most \(2(2m^{\ell}a^{\ell})^{H}=2^{O(\ell H\log m)}=k^{O(1)}\) vertices.
Multiplying all weights by \((2m^{\ell})^{H}=2^{O(\ell H\log m)}=k^{O(1)}\) makes them positive integers bounded by \(k^{O(1)}\), and replacing every edge of integer weight \(q\) by a path of \(q\) edges of cost \(1\) gives an instance with \(k^{O(1)}\) vertices, unit costs, the same groups, and optimum multiplied by \((2m^{\ell})^{H}\); approximation ratios and the number \(k\) of groups are unchanged.
Hence, the hardness of~\cite[Theorem 1.1]{halperin2003polylogarithmic} holds for these instances. For the randomized case, the gap reduction of Halperin and Krauthgamer~\cite[Sections 4.1--4.3]{halperin2003polylogarithmic} has perfect completeness and high-probability soundness. Composing it with a randomized approximation crossing the gap and amplifying the approximation by keeping the cheapest verified feasible output gives a bounded-error quasi-polynomial-time decision algorithm. For sufficiently large inputs, each of the reduction and approximation error probabilities can be made at most $1/6$; independent repetitions of the whole procedure and majority vote give success probability at least $2/3$. This justifies the bounded-error assumption above.
For DST, orient all tree edges away from the root and, for every group \(g_j\), add a terminal \(t_j\) and arcs of cost \(0\) from all leaves of \(g_j\) to \(t_j\); feasible solutions map in both directions without increasing cost, and the number \(n'\) of vertices is \(k^{O(1)}\) with \(n'\ge k\), so \(\log n'=\Theta(\log k)\).
\end{proof}

\begin{corollary}\label{cor:gst-hard}
Under the respective randomized and deterministic hardness assumptions of Lemma~\ref{lem:gst-unit}, for every \(\epsilon>0\), non-strict \(2\)-TSA cannot be approximated in polynomial time (with success probability at least $2/3$ in the randomized case) within a factor \(O(\log^{2-\epsilon}n)\).
In particular, it is harder to approximate than strict \(2\)-TSA, which admits an \(O(\log n)\)-approximation (Corollary~\ref{cor:tsa_strict}).
\end{corollary}
\begin{proof}
Apply Theorem~\ref{thm:gst-equiv}(b) to the instances of Lemma~\ref{lem:gst-unit} (unit costs, \(k^{O(1)}\) vertices, \(k\) groups).
The resulting \(2\)-TSA instance has \(n=k^{O(1)}\) vertices and \(n\ge k\), so \(\log n=\Theta(\log k)\), and an \(\alpha\)-approximation for it yields an \(\alpha\)-approximation for \gst{}.
\end{proof}

\noindent\textbf{Remarks.}
(1)~If $\Gamma$ is a star rooted at its center with unit costs and the groups consist of leaves, \gst{} becomes \textsc{Set Cover}: the selected leaves must intersect every group. Part~(b) applied to such instances therefore gives a reduction from \textsc{Set Cover} to non-strict $2$-TSA, of the same shape as the \textsc{Hitting Set} reduction of~\cite[Theorem 4]{bellitto2025temporal}.
(2)~The argument is specific to two time steps.
For \(T\ge3\), choices at intermediate snapshots affect the reachability sets available at later snapshots, so the cost decomposition of Lemma~\ref{lem:cost-formula} does not directly extend to a single \gst{} instance.

\subsection{Implications for TCA}
Theorem~\ref{thm:tca_base_lower} proves subexponential inapproximability of non-strict $T$-TCA for $T\geq6$ and strict $T$-TCA for $T\geq24$. Hence for any constant $T\geq24$, strict TSA has a logarithmic randomized approximation threshold while strict TCA has a subexponential randomized lower bound, assuming $\np\not\subseteq\mathsf{BPTIME}(n^{\mathrm{polylog}\,n})$. This separates the randomized problems at bounded lifespan. For deterministic algorithms the MAL transfer already gives the all-pairs lower bound for $T\geq3$.

\section{Conclusion and Open Problems}
\label{sec:conclusion}

Our equivalences transfer approximation and hardness results from binary-weight temporal connectivity problems to TSA and TCA. Bounding the lifespan yields a tight logarithmic randomized threshold for strict TSA (for constant $T\geq2$), a polylogarithmic approximation for non-strict $2$-TSA, and an $O(n^{2/3+\epsilon})$-approximation for TCA at constant lifespan in both journey models, and all results are summarized in Table~\ref{tab:summary}.

Several open problems remain:
\begin{itemize}
  
  \item \emph{Non-strict TSA: closing the gap.} For every constant lifespan \(T\ge2\), non-strict TSA is \(\Omega(\log^{2-\epsilon}n)\)-hard (Corollary~\ref{cor:gst-hard}, via \(2\)-TSA $\subseteq$ \(T\)-TSA), while the best polynomial-time upper bound is \(O(\log^3 n)\) for \(T=2\) and \(O(n^{\epsilon})\) for \(T\ge3\). Can the gap at $T=2$ be narrowed, and can the bound for $T\geq3$ be improved to polylogarithmic?
  \item \emph{\fpt-time approximation.}
  Our $O(T\log n)$-approximation for strict TSA runs in $n^{O(T)}$ time, which is \xp, not \fpt, in $T$.
  As observed in Section~\ref{sec:para-cor}, no randomized \fpt-in-$T$ algorithm can approximate TSA within $o(\log n)$ with success probability at least $2/3$ unless $\np\subseteq\mathsf{RP}$. This also rules out randomized exact solving in \fpt\ time under the same assumption.
  What ratio \emph{can} be attained in genuine \fpt\ time $f(T)\cdot n^{O(1)}$ is therefore open: for strict TSA, can the $\Theta(\log n)$ ratio be reached in \fpt\ time, or is \xp\ inherent? For TCA the same question is open.
\end{itemize}

\bibliographystyle{unsrt}
\bibliography{references}  

\end{document}